\documentclass[10pt,journal]{IEEEtran}
\usepackage{amsmath,amssymb,amsthm,bm}
\usepackage{graphicx,booktabs,cite,microtype}
\usepackage[caption=false,font=footnotesize]{subfig}
\usepackage[hidelinks]{hyperref}

\newtheorem{theorem}{Theorem}
\newtheorem{proposition}[theorem]{Proposition}
\newcounter{algorithm}
\hypersetup{
 pdftitle={Temporal Rank Restoration for Blind Estimation of Frequency Offsets in Partly Calibrated Arrays},
 pdfauthor={Jialang Li, Lutao Liu, and Muran Guo},
 pdfsubject={Relative frequency offsets in partly calibrated arrays},
 pdfkeywords={Temporal rank restoration, subspace fitting, frequency offset estimation}
}
\begin{document}
\title{Temporal Rank Restoration for Blind Estimation\\of Frequency Offsets in Partly Calibrated Arrays}
\author{Jialang Li,~\IEEEmembership{Student Member,~IEEE,} Lutao Liu,~\IEEEmembership{Senior Member,~IEEE,} and Muran Guo,~\IEEEmembership{Member,~IEEE}
\thanks{Jialang Li, Lutao Liu, and Muran Guo are with the College of Information and Communication Engineering, Harbin Engineering University, Harbin 150001, China (e-mail: \mbox{lijialang@hrbeu.edu.cn}, \mbox{liulutao@hrbeu.edu.cn}, \mbox{guomuran@hrbeu.edu.cn}). \textit{(Corresponding author: Lutao Liu.)}}}
\maketitle

\begin{abstract}
In partly calibrated arrays, frequency mismatches among subarray receivers can impair coherent direction finding even when sampling is synchronized. A constant frequency offset introduces a linear phase drift common to all sources at a subarray, whereas a subarray displacement introduces a source-dependent static phase shift. We propose temporal rank restoration (TRR) for blind estimation of the relative receiver frequency offsets. The proposed approach exploits the fact that frequency compensation preserves the singular values of each subarray data matrix but can change the rank of the stacked noiseless observations. For \(K\) sources, TRR estimates the offsets by fitting a common \(K\)-dimensional temporal subspace to the compensated data without prior knowledge of the array manifold or the source waveforms. Under full temporal excitation, we prove that the Hessian of the noiseless rank-fitting criterion at the true relative offsets is positive definite if and only if the graph induced by the spatial signal projector is connected. We bound the local curvature using a weighted graph Laplacian and derive the exact gradient and Hessian from three spatial moments under an eigengap condition. Numerical results show that, for long records at moderate to high signal-to-noise ratios, the mean squared error of the offset estimates is close to the conditional Cramér–Rao bound.
\end{abstract}


\section{Introduction}\label{sec:introduction}
\IEEEPARstart{I}{n} passive radio direction finding, several antenna subarrays can be deployed along a common baseline to increase the array aperture. Each subarray may use a separate local oscillator to downconvert the signals received by its sensors. With synchronized sampling, a mismatch between oscillator frequencies still causes the relative phase between subarrays to drift across snapshots~\cite{InserraTonello2011,Larsson2024}. Over a long record, a small mismatch can substantially reduce the sample cross-covariance between subarrays and impair coherent direction finding.

\begin{figure*}[!t]
\centering
\includegraphics[width=\textwidth]{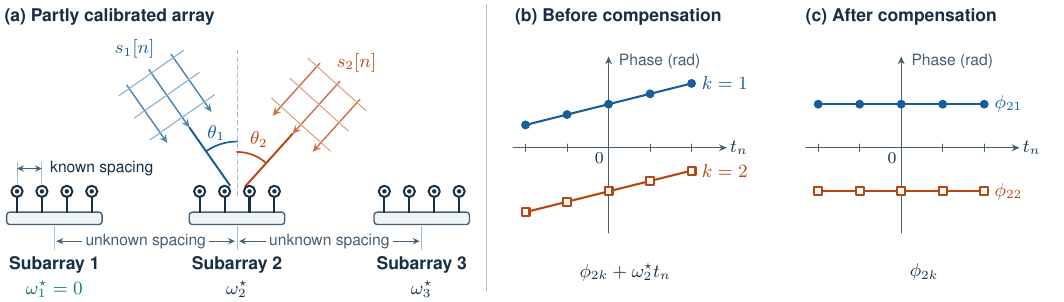}
\caption{Phase drift in a partly calibrated array. (a) Two plane waves impinge on three subarrays with unknown relative positions. (b) At subarray~2, the unwrapped calibration phases have the same slope $\omega_2^\star$ and different intercepts. (c) Exact compensation preserves the intercepts $\phi_{21}$ and $\phi_{22}$.}
\label{fig:array}
\end{figure*}

In a partly calibrated array (PCA), the sensor positions within each subarray are known, but the relative positions of the subarrays are uncertain. As illustrated in Fig.~\ref{fig:array}, a subarray displacement introduces a static phase shift that depends on the direction of arrival (DOA) of each source. A constant receiver frequency offset adds the same phase slope to all sources at that subarray. Our goal is to estimate the relative frequency offsets directly from the observations and remove the drift before estimating the DOAs.

The rank reduction estimator (RARE) and related coherent DOA estimators exploit the known local steering vectors while allowing for unknown intersubarray parameters~\cite{PesaventoGershmanWong2002,SeeGershman2004}. Other methods impose a rank-one structure on the signal block for each active direction~\cite{SteffensPesavento2018}, recover the steering matrix under multiple calibration errors~\cite{Su2025}, or jointly estimate DOAs and subarray orientations~\cite{LiLiuGuo2026}. These methods rely on an array response that remains fixed across snapshots. Noncoherent methods can estimate the DOAs from local sample covariances alone~\cite{Suleiman2018,Leite2024}. These covariances are invariant to frequency correction because the common phase factor cancels in each within-subarray cross-product.

Several approaches estimate the phase shifts explicitly. Gao \emph{et al.} used blind source separation to recover the static phases due to position errors~\cite{Gao2025}. Tirer and Bialer estimated the subarray phases for candidate directions from a single snapshot~\cite{TirerBialer2020} and subsequently allowed the phases to vary across snapshots~\cite{TirerBialer2022}. Their multisnapshot formulation exploits a common angular support and a separate rank-one structure at each snapshot. A constant frequency offset links the phases across snapshots through a single slope shared by all sources at each subarray.

Frequency synchronization methods can use pairwise offset measurements~\cite{DuWu2013}, dedicated synchronization signals~\cite{Ganesan2024}, or calibration sources~\cite{Ding2026}. Blind estimators can exploit the polyphase components of oversampled signals~\cite{Yu2007} or the structure of orthogonal frequency-division multiplexing~\cite{Feng2019}. In passive direction finding, the receivers may have access only to time-aligned mixtures of unknown waveforms, with no calibration signal or prescribed modulation format.

For a single unknown waveform, exact compensation makes the noiseless sensor records proportional. Differential Doppler estimators~\cite{Wax1982} and largest-eigenvalue criteria for direct localization and velocity estimation~\cite{AmarWeiss2008,Wang2022} exploit this property. With multiple sources, different sensors generally observe different mixtures. Even after exact compensation, the row spaces of two subarray data matrices need not coincide. In particular, when every subarray has fewer sensors than sources, no subarray can supply a complete set of reference waveforms. Classical spatial subspace fitting~\cite{VibergOttersten1991} uses a parameterized array response, which would couple frequency calibration to the unknown directions and static phases.

In synchronization from pairwise measurements, the edges of a graph specify which relative quantities are observed~\cite{Barooah2008,Singer2011}. Graph connectivity determines whether exact phase differences suffice to recover all relative phases and enters performance analyses of calibration and synchronization~\cite{Larsson2024,Boumal2014}. In blind gain and phase calibration, identifiability depends on the structure of a known basis~\cite{LiLeeBresler2017} and the number of observations~\cite{LiLeeBresler2016}. Here we lack both pairwise offset measurements and a known spatial basis. A relative frequency shift is unobservable if the unknown waveforms and mixing coefficients can absorb it. To the best of our knowledge, no prior work has addressed blind estimation of relative receiver frequency offsets in partly calibrated arrays with multiple sources when both the source waveforms and the source-dependent static phases are unknown.

Under the rank assumptions in Section~\ref{sec:model}, the stacked noiseless data matrix has rank $K$ after exact compensation. Its rows span the source waveform space, although each subarray may span only part of it. An incorrect relative offset can increase the rank. We estimate the offsets by minimizing the energy outside the best-fitting $K$-dimensional temporal subspace of the compensated data. To find which shifts the fit can absorb, we examine how the spatial signal projector couples the subarrays.

The main contributions are as follows.
\begin{enumerate}
\item \emph{Problem formulation.}We formulate the problem of blindly estimating relative receiver frequency offsets from multisource observations in partly calibrated arrays. The proposed model incorporates both unknown source-dependent static phase shifts and a linear phase drift shared by all sources at each subarray. The formulation allows every subarray to have fewer sensors than sources.
\item \emph{Temporal rank restoration (TRR).} We reduce blind frequency calibration to minimizing a sum of trailing eigenvalues over $L-1$ relative offsets, where $L$ is the number of subarrays. The criterion requires neither steering vectors nor preliminary waveform estimates. Under an eigengap condition, three spatial moments yield the exact gradient and Hessian for joint refinement.
\item \emph{Local identifiability and curvature.} Under full temporal excitation, we show that connectivity of the projector graph is necessary and sufficient for regular local identifiability under the rank relaxation. A weighted graph Laplacian yields bounds on the local curvature.
\item \emph{Conditional performance bounds.} For the structured array model, we derive conditional Cram\'er--Rao bounds for relative offset and DOA estimation and quantify the effect of unknown offsets on angular information.
\end{enumerate}

\noindent\textit{Notation.} Bold lowercase and uppercase letters denote vectors and matrices. We use $(\cdot)^{\mathsf T}$, $(\cdot)^{\mathsf H}$, $(\cdot)^\dagger$, and $\overline{(\cdot)}$ for transpose, Hermitian transpose, Moore--Penrose inverse, and complex conjugation, respectively, and $\mathrm{i}^2=-1$. We order the eigenvalues of Hermitian matrices and all singular values in nonincreasing order. We use $\|\cdot\|_F$, $\|\cdot\|_2$, and $\|\cdot\|_\infty$ for the Frobenius, spectral or Euclidean, and vector maximum norms, respectively. For complex matrices, $\langle\bm{A},\bm{B}\rangle=\operatorname{Re}\operatorname{tr}(\bm{A}^{\mathsf H}\bm{B})$ and $[\bm{A},\bm{B}]=\bm{A}\bm{B}-\bm{B}\bm{A}$. We write $\operatorname{col}_\ell\{\bm{A}_\ell\}$ for vertical concatenation and $\bm{A}_{\ell m}$ for the $(\ell,m)$th subarray block of a spatial matrix. Angular derivatives are taken in radians.

\section{Signal Model and Problem Formulation}\label{sec:model}

\subsection{Subarray Observations}
Consider $K$ far-field narrowband sources observed by $L\geq 2$ subarrays. Subarray $\ell$ comprises $M_\ell$ calibrated sensors, and $M=\sum_{\ell=1}^L M_\ell$.

Let $\bm{a}_\ell(\theta)\in\mathbb C^{M_\ell}$ denote the steering vector in the known local coordinate system of subarray~$\ell$. We assume calibrated amplitudes and phase-only responses, with $\|\bm{a}_\ell(\theta)\|_2^2=M_\ell$. Following the partly calibrated array model~\cite{PesaventoGershmanWong2002,SeeGershman2004}, we write the response to source~$k$ as
\begin{equation}\label{eq:local-response}
 \bm{f}_{\ell k}=\bm{a}_\ell(\theta_k)e^{\mathrm{i}\phi_{\ell k}},\qquad
 \bm{F}_\ell=[\bm{f}_{\ell 1},\ldots,\bm{f}_{\ell K}].
\end{equation}
At each subarray, the static phases $\phi_{\ell k}$ are free parameters with no geometric constraints across sources.

The receivers acquire $N$ aligned snapshots with sampling interval $T_s$. A frequency offset $\Delta f$ gives a phase increment $\omega=2\pi\Delta f T_s$ in radians per snapshot. With the time origin at the center of the record, let
\begin{align}
 t_n&=n-(N-1)/2,\quad n=0,\ldots,N-1,\label{eq:times}\\
 \bm{D}(\omega)&=\operatorname{diag}\bigl(e^{\mathrm{i}\omega t_0},\ldots,e^{\mathrm{i}\omega t_{N-1}}\bigr).
 \label{eq:temporal-modulation}
\end{align}
Changing the time origin adds a constant phase at each subarray, which the phases in~\eqref{eq:local-response} absorb. Denote the common source matrix by $\bm{S}=[\bm{s}[0],\ldots,\bm{s}[N-1]]\in\mathbb C^{K\times N}$. The observations at subarray~$\ell$ are
\begin{equation}\label{eq:model}
 \bm{Y}_\ell=\bm{F}_\ell\bm{S}\bm{D}(\omega_\ell^\star)+\bm{V}_\ell,
 \qquad \ell=1,\ldots,L,
\end{equation}
where $\omega_\ell^\star$ is constant throughout the record. The noise entries are independent, zero-mean, proper complex Gaussian random variables of variance $\sigma^2>0$ and are independent of the signals. We exclude timing errors and waveform dilation.

We take the source samples as unknown deterministic quantities. We assume that $K<\min(M,N)$ is known and that $\bm{S}$ and $\bm{F}=\operatorname{col}_\ell\{\bm{F}_\ell\}$ both have rank $K$. These assumptions allow $K>\max_\ell M_\ell$.

\subsection{Relative Frequency Offsets}
The source samples can absorb any frequency shift shared by all receivers. Indeed, for every $\alpha\in\mathbb R$,
\begin{equation}\label{eq:frequency-gauge}
 \bm{S}\bm{D}(\omega_\ell^\star)
 =[\bm{S}\bm{D}(-\alpha)]\bm{D}(\omega_\ell^\star+\alpha).
\end{equation}
We choose subarray~1 as the reference and set $\omega_1^\star=0$. Likewise, we absorb the phase of each source at the reference subarray into the corresponding row of $\bm{S}$ and set $\phi_{1k}=0$.

Let $a=\{2,\ldots,L\}$ and $\bm{x}=\bm{\omega}_a$. Given a bound $0<\Omega<\pi$ on the magnitude of each relative offset, define
\begin{equation}\label{eq:offset-domain}
 \mathcal O=\{\bm{\omega}\in\mathbb R^L:\omega_1=0,\ \bm{\omega}_a\in\mathcal B\},
 \quad \mathcal B=[-\Omega,\Omega]^{L-1}.
\end{equation}
We estimate $\bm{\omega}_a^\star$ using the data, the subarray partition, $K$, and $\Omega$. We use the local steering vectors only for subsequent direction-of-arrival (DOA) estimation.

\section{Temporal Rank Restoration}\label{sec:criterion}

\subsection{A Common Temporal Subspace}
Right multiplication by $\bm{D}(-\omega_\ell)$ preserves all singular values of $\bm{Y}_\ell$ but can change the alignment of its row space with those of the other subarrays. We therefore fit the compensated records jointly.

For any $\bm{\omega}\in\mathbb R^L$, define the compensated data matrix
\begin{equation}\label{eq:compensated-data}
 \bm{Z}(\bm{\omega})=\operatorname{col}_{\ell=1}^L
        \{\bm{Y}_\ell\bm{D}(-\omega_\ell)\}.
\end{equation}
In the absence of noise, block $\ell$ is
\begin{equation}\label{eq:residual-modulation}
 \bm{Z}_\ell(\bm{\omega})=\bm{F}_\ell\bm{S}\bm{D}(\omega_\ell^\star-\omega_\ell).
\end{equation}
At the true offsets, the rows of every block lie in the row space of $\bm{S}$. Together they span this space since $\bm{F}$ has full column rank. Hence
\begin{equation}\label{eq:true-low-rank}
 \bm{Z}(\bm{\omega}^\star)=\bm{X}_0=\bm{F}\bm{S},\qquad \operatorname{rank}(\bm{X}_0)=K.
\end{equation}
Unequal residual offsets can increase this rank. In noise, we measure how well a common $K$-dimensional temporal subspace fits the compensated records.

\subsection{Concentrated Likelihood}
We retain the rank constraint in~\eqref{eq:true-low-rank} and relax the dependence of $\bm{F}$ on the directions and phases. Let $\bm{X}$ be an arbitrary matrix of rank at most $K$ with row blocks $\bm{X}_\ell$. For fixed noise variance, the negative log-likelihood of this model, up to an additive constant, is
\begin{equation}\label{eq:relaxed-likelihood}
 \mathcal L(\bm{\omega},\bm{X})
 =\frac{1}{\sigma^2}\sum_{\ell=1}^{L}
   \|\bm{Y}_\ell-\bm{X}_\ell\bm{D}(\omega_\ell)\|_F^2.
\end{equation}
Right multiplication of each residual by $\bm{D}(-\omega_\ell)$ preserves its norm. In the rank-relaxed model, minimizing~\eqref{eq:relaxed-likelihood} over $\bm{X}$ and scaling by $\sigma^2$ yields
\begin{equation}\label{eq:rank-criterion}
 f(\bm{\omega})=\min_{\operatorname{rank}(\bm{X})\le K}
             \|\bm{Z}(\bm{\omega})-\bm{X}\|_F^2.
\end{equation}

For fixed $\bm{\omega}$, let $\bm{U}_s\bm{\Sigma}_s\bm{V}_s^{\mathsf H}$ contain the leading $K$ terms of the singular value decomposition (SVD) of $\bm{Z}=\bm{Z}(\bm{\omega})$. By the best low-rank approximation theorem~\cite{EckartYoung1936}, a minimizer and its residual energy are
\begin{align}
 \widehat{\bm{X}}_K&=\bm{U}_s\bm{\Sigma}_s\bm{V}_s^{\mathsf H}
                 =\bm{U}_s\bm{U}_s^{\mathsf H}\bm{Z},\label{eq:best-rank-fit}\\
 f(\bm{\omega})&=\sum_{i=K+1}^{\min(M,N)}\sigma_i^2(\bm{Z}).\label{eq:tail-singular-values}
\end{align}
For $K<N<M$, only the $N-K$ smallest singular values contribute to~\eqref{eq:tail-singular-values}. For $N\le K$, every compensated matrix has rank at most $K$, so $f$ vanishes for all trial offsets.

\begin{figure}[!t]
\centering
\includegraphics[width=\columnwidth]{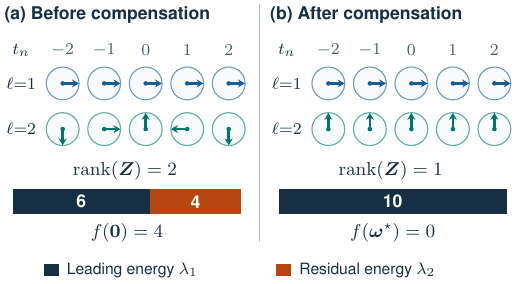}
\caption{Noiseless rank restoration for two single-sensor subarrays and one source with $s[n]=1$, $\bm{F}=(1,\mathrm{i})^{\mathsf T}$, and $\bm{\omega}^\star=(0,\pi/2)^{\mathsf T}$. Arrows represent sample phasors. Bar segments give the eigenvalues of $\bm{C}_0$.}
\label{fig:rank}
\end{figure}

Defining the spatial Gram matrix $\bm{C}_0(\bm{\omega})=\bm{Z}\bm{Z}^{\mathsf H}$, we obtain the temporal rank restoration (TRR) criterion
\begin{equation}\label{eq:tail-eigenvalues}
 \underset{\bm{\omega}\in\mathcal O}{\operatorname{minimize}}\quad
 f(\bm{\omega})=\sum_{i=K+1}^{M}\lambda_i\bigl(\bm{C}_0(\bm{\omega})\bigr).
\end{equation}
This elimination is analogous to variable projection in separable least squares~\cite{GolubPereyra1973}. Irrespective of the number of source samples, the search involves only $L-1$ real variables. Compensation preserves the total energy,
\begin{equation}\label{eq:energy-invariance}
 \operatorname{tr}\bm{C}_0(\bm{\omega})=\sum_{\ell=1}^L\|\bm{Y}_\ell\|_F^2.
\end{equation}
Minimizing the residual energy thus maximizes the energy in the leading $K$ components. For $K=1$, this gives the largest-eigenvalue criterion of single-emitter Doppler processing~\cite{AmarWeiss2008,Wang2022}, here optimized over the relative receiver offsets. In Fig.~\ref{fig:rank}, the two rows become proportional after compensation even though their phases still differ by $\pi/2$. The leading eigenvalue increases from 6 to 10, leaving zero residual energy.

Continuity of $f$ on the compact set $\mathcal O$ ensures that a minimizer exists. Section~\ref{sec:solver} develops a local method for solving~\eqref{eq:tail-eigenvalues}.

\subsection{Ambiguities of the Rank Criterion}
Two invariances hold for every data realization. A common shift gives
\begin{equation}\label{eq:common-shift-invariance}
 \bm{Z}(\bm{\omega}+\alpha\bm{1}_L)=\bm{Z}(\bm{\omega})\bm{D}(-\alpha),
\end{equation}
so the singular values of the stack are unchanged. A shift of $2\pi q$ in a single coordinate, $q\in\mathbb Z$, multiplies that block by the constant
\begin{equation}\label{eq:frequency-periodicity}
 e^{-\mathrm{i} 2\pi q t_n}=e^{\mathrm{i}\pi q(N-1)}.
\end{equation}
This left unitary transformation also preserves the singular values. The constraints $\omega_1=0$ and $\Omega<\pi$ remove both ambiguities, but distinct feasible offsets can still yield rank $K$.

\section{Local Identifiability and Curvature}\label{sec:identifiability}
When the rank-$K$ fit is recomputed, only the component of the data perturbation normal to the rank-$K$ manifold contributes to the first-order residual.

\subsection{Local Expansion of the Rank-Fitting Error}
Let
\begin{equation}\label{eq:true-svd}
 \bm{X}_0=\bm{U}\bm{\Sigma}\bm{V}^{\mathsf H}
\end{equation}
be the compact SVD of $\bm{X}_0=\bm{F}\bm{S}$, with $\bm{U}\in\mathbb C^{M\times K}$, $\bm{V}\in\mathbb C^{N\times K}$, and $\bm{\Sigma}\succ0$. The orthogonal projectors onto the spatial and temporal signal subspaces are $\bm{P}=\bm{U}\bm{U}^{\mathsf H}$ and $\bm{P}_t=\bm{V}\bm{V}^{\mathsf H}$, respectively. Denote by $\bm{E}_\ell$ the diagonal projector onto the sensor rows of subarray~$\ell$ and set $\bm{T}=\operatorname{diag}(t_0,\ldots,t_{N-1})$.

For an offset perturbation $\bm{h}\in\mathbb R^L$, define
\begin{equation}\label{eq:offset-operator}
 \bm{H}(\bm{h})=\sum_{\ell=1}^L h_\ell\bm{E}_\ell.
\end{equation}
The $n$th compensated snapshot is then $e^{-\mathrm{i} t_n\bm{H}(\bm{h})}\bm{x}_0[n]$, where $\bm{x}_0[n]$ is the corresponding column of $\bm{X}_0$. Expanding each column about $\bm{h}=0$ yields
\begin{equation}\label{eq:data-perturbation}
 \bm{Z}(\bm{\omega}^\star+\bm{h})
 =\bm{X}_0-\mathrm{i}\bm{H}(\bm{h})\bm{X}_0\bm{T}+O(\|\bm{h}\|_2^2).
\end{equation}

\begin{figure*}[!t]
\centering
\includegraphics[width=\textwidth]{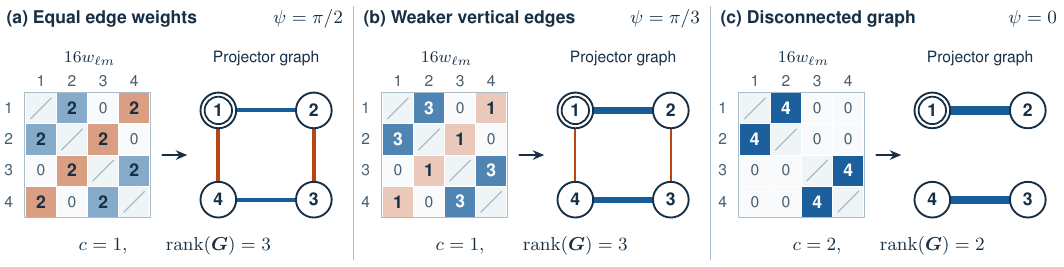}
\caption{Projector graphs for four single-sensor subarrays with $\operatorname{rank}(\bm{W})=K=2$. Off-diagonal entries give $16w_{\ell m}=16\|\bm{P}_{\ell m}\|_F^2$. Edge widths scale with $w_{\ell m}$. The double circle marks the reference. In (c), a common frequency shift of subarrays~3 and~4 leaves the noiseless fit unchanged.}
\label{fig:graph}
\end{figure*}

The first-order changes that the fit can absorb form the tangent space of the rank-$K$ manifold $\mathcal M_K$ at $\bm{X}_0$. Following the fixed-rank construction for real matrices~\cite{Vandereycken2013}, we express a nearby complex matrix in the unitary bases $[\bm{U},\bm{U}_\perp]$ and $[\bm{V},\bm{V}_\perp]$. Its leading $K\times K$ block $\bm{A}$ is nonsingular near $\bm{\Sigma}$. The matrix has rank $K$ precisely when the Schur complement of $\bm{A}$ vanishes, giving the block representation
\begin{equation}\label{eq:rank-chart}
 \begin{bmatrix}
  \bm{A}&\bm{B}\\
  \bm{C}&\bm{C}\bm{A}^{-1}\bm{B}
 \end{bmatrix}.
\end{equation}
At $\bm{X}_0$ both $\bm{B}$ and $\bm{C}$ vanish. Hence the lower-right block has zero differential, whereas the other three blocks can vary freely. In the original coordinates,
\begin{equation}\label{eq:tangent-space}
 T_{\bm{X}_0}\mathcal M_K
 =\{\bm{\Delta}:(\bm{I}_M-\bm{P})\bm{\Delta}(\bm{I}_N-\bm{P}_t)=0\}.
\end{equation}
The four block subspaces in~\eqref{eq:rank-chart} are orthogonal under the Frobenius inner product. Projection onto the normal space thus retains only the lower-right block,
\begin{equation}\label{eq:normal-projector}
 \Pi_{\rm N}(\bm{\Delta})
 =(\bm{I}_M-\bm{P})\bm{\Delta}(\bm{I}_N-\bm{P}_t).
\end{equation}
The left factor removes changes of the form $\bm{F}\,\mathrm{d}\bm{S}$, and the right factor removes those of the form $(\mathrm{d}\bm{F})\bm{S}$.

Let $\Pi_K$ denote the best rank-$K$ approximation. The gap $\sigma_K(\bm{X}_0)>\sigma_{K+1}(\bm{X}_0)=0$ ensures that $\Pi_K$ is unique and smooth near $\bm{X}_0$. Its differential at $\bm{X}_0$ maps into the tangent space. Since the fitting residual vanishes at $\bm{X}_0$ and is orthogonal to the tangent space at each nearby fit, its differential at $\bm{X}_0$ is the normal projection. Applying~\eqref{eq:normal-projector} to the linear term of~\eqref{eq:data-perturbation} gives
\begin{equation}\label{eq:normal-map}
 \mathcal N(\bm{h})
 =-\mathrm{i}(\bm{I}_M-\bm{P})\bm{H}(\bm{h})\bm{X}_0\bm{T}(\bm{I}_N-\bm{P}_t).
\end{equation}
The residual therefore satisfies
\begin{equation}\label{eq:residual-expansion}
 \bm{Z}(\bm{\omega}^\star+\bm{h})-\Pi_K[\bm{Z}(\bm{\omega}^\star+\bm{h})]
 =\mathcal N(\bm{h})+O(\|\bm{h}\|_2^2).
\end{equation}
With $\bm{e}_\ell$ denoting the $\ell$th coordinate vector, define the real Gram matrix $\bm{G}$ of this linear map by
\begin{equation}\label{eq:gram-definition}
 G_{\ell m}=\operatorname{Re}\operatorname{tr}\{
 \mathcal N(\bm{e}_\ell)^{\mathsf H}\mathcal N(\bm{e}_m)\}.
\end{equation}
Taking the squared Frobenius norm in~\eqref{eq:residual-expansion} yields
\begin{equation}\label{eq:local-objective}
 f(\bm{\omega}^\star+\bm{h})
 =\bm{h}^{\mathsf T}\bm{G}\bm{h}+O(\|\bm{h}\|_2^3).
\end{equation}
Thus $2\bm{G}$ is the noiseless Hessian at $\bm{\omega}^\star$. We define \emph{regular local identifiability} of the relative offsets under the rank relaxation by $\bm{G}_{aa}\succ0$. Equivalently, every nonzero perturbation with $h_1=0$ leaves a first-order residual after refitting.

\subsection{Subarray Coupling and the Null Space of the Hessian}\label{sec:coupling}
Collect the time-dependent factors of~\eqref{eq:normal-map} in
\begin{equation}\label{eq:temporal-factor}
 \bm{W}=\bm{\Sigma}\bm{V}^{\mathsf H}\bm{T}(\bm{I}_N-\bm{P}_t).
\end{equation}
Then
\begin{equation}\label{eq:factored-normal-map}
 \mathcal N(\bm{h})=-\mathrm{i}(\bm{I}_M-\bm{P})\bm{H}(\bm{h})\bm{U}\bm{W}.
\end{equation}
If $\bm{W}$ has full row rank, the null space of $\mathcal N$ depends only on the spatial signal subspace. We call this condition on $\bm{W}$ \emph{full temporal excitation}. Section~\ref{sec:temporal-excitation} expresses it in terms of the source waveforms.

In the projector graph (Fig.~\ref{fig:graph}), each vertex represents a subarray. An edge joins distinct vertices $\ell$ and $m$ if and only if $\bm{P}_{\ell m}\ne0$. Since $\bm{P}$ is Hermitian, the graph is undirected. In a measurement graph~\cite{Barooah2008,Singer2011}, removing an edge amounts to withholding a relative observation. Here an edge can be absent even when both subarrays observe every source and all snapshots are available.

Consider the four single-sensor subarrays in Fig.~\ref{fig:graph}(c). The exactly compensated noiseless records are $s_1+s_2$ at the first two receivers and $s_1-s_2$ at the last two. The spatial signal subspace consists of vectors of the form $(u,u,v,v)^{\mathsf T}$. Its projector averages the entries within each pair, so the pairs form separate connected components. A common frequency shift of the last two records leaves at most two distinct rows and hence zero rank-fitting error.

\begin{theorem}[Projector graph]\label{thm:graph}
Suppose $\operatorname{rank}(\bm{W})=K$ and let $\mathcal C_1,\ldots,\mathcal C_c$ be the connected components of the graph of $\bm{P}$. Then
\begin{equation}\label{eq:graph-kernel}
 \ker\bm{G}=\operatorname{span}_{\mathbb R}
 \{\bm{1}_{\mathcal C_1},\ldots,\bm{1}_{\mathcal C_c}\},
\end{equation}
where $\bm{1}_{\mathcal C_j}$ is the indicator vector of $\mathcal C_j$. Thus $\operatorname{rank}(\bm{G})=L-c$, and $\bm{G}_{aa}\succ0$ if and only if the graph is connected. In this case $\bm{\omega}^\star$ is a strict local minimizer of the noiseless criterion with $\omega_1=0$.
\end{theorem}
\begin{proof}
By~\eqref{eq:gram-definition}, $\bm{h}^{\mathsf T}\bm{G}\bm{h}=\|\mathcal N(\bm{h})\|_F^2$. Since $\bm{W}$ has a right inverse, \eqref{eq:factored-normal-map} gives
\begin{equation}\label{eq:kernel-spatial}
 \mathcal N(\bm{h})=0
 \quad\Longleftrightarrow\quad
 (\bm{I}_M-\bm{P})\bm{H}(\bm{h})\bm{U}=0.
\end{equation}
Writing $\bm{H}=\bm{H}(\bm{h})$, the condition on the right is equivalent to $(\bm{I}_M-\bm{P})\bm{H}\bm{P}=0$. Its adjoint gives $\bm{P}\bm{H}(\bm{I}_M-\bm{P})=0$. Together these identities yield $\bm{H}\bm{P}=\bm{P}\bm{H}\bm{P}=\bm{P}\bm{H}$, or
\begin{equation}\label{eq:commutator-zero}
 [\bm{H}(\bm{h}),\bm{P}]=0.
\end{equation}
Conversely, commutation implies $(\bm{I}_M-\bm{P})\bm{H}\bm{P}=0$. In subarray coordinates,
\begin{equation}\label{eq:block-commutator}
 [\bm{H}(\bm{h}),\bm{P}]_{\ell m}=(h_\ell-h_m)\bm{P}_{\ell m}.
\end{equation}
Hence $\bm{h}\in\ker\bm{G}$ precisely when its entries agree along each edge, or equivalently, when they are constant on each connected component. This proves~\eqref{eq:graph-kernel} and the rank formula.

Fixing $h_1=0$ sets the constant on the component containing the reference to zero. The remaining null space is trivial exactly when $c=1$. In that case, let $\gamma=\lambda_{\min}(\bm{G}_{aa})>0$. By~\eqref{eq:local-objective}, for all sufficiently small perturbations,
\begin{equation}\label{eq:strict-local-bound}
 f(\bm{\omega}^\star+\bm{h})\ge\frac{\gamma}{2}\|\bm{h}_a\|_2^2,
 \qquad h_1=0.
\end{equation}
Since $f(\bm{\omega}^\star)=0$, the bound gives a strict local minimum over $\mathcal O$, including when $\bm{\omega}_a^\star$ lies on the boundary of $\mathcal B$.
\end{proof}

The projector $\bm{P}=\bm{F}(\bm{F}^{\mathsf H}\bm{F})^{-1}\bm{F}^{\mathsf H}$ depends on the entire array. No individual $\bm{F}_\ell$ needs full column rank.

A disconnected graph gives rise to an exact ambiguity even when $\bm{W}$ is rank deficient. For any $\bm{h}$ constant on each component, \eqref{eq:block-commutator} implies that $e^{-\mathrm{i} t_n\bm{H}(\bm{h})}$ commutes with $\bm{P}$. Every perturbed snapshot therefore satisfies
\begin{equation}\label{eq:component-invariance}
 e^{-\mathrm{i} t_n\bm{H}(\bm{h})}\bm{x}_0[n]\in\operatorname{range}(\bm{P}).
\end{equation}
The compensated matrix has rank at most $K$ and retains rank $K$ for all sufficiently small shifts by continuity of $\sigma_K$. Its fitting error is zero. If $\bm{\omega}_a^\star$ lies in the interior of $\mathcal B$, each of the $c-1$ components that exclude the reference can thus be shifted independently.

\subsection{Bounds on the Local Curvature}
Connectivity alone gives no measure of the sensitivity to an offset error. Assign the weight $w_{\ell m}=\|\bm{P}_{\ell m}\|_F^2$ to each pair $\ell\ne m$. Let $\bm{L}_w$ denote the graph Laplacian with off-diagonal entries $-w_{\ell m}$ and diagonal entries $\sum_{m\ne\ell}w_{\ell m}$.

In Fig.~\ref{fig:graph}, $\bm{S}=[\bm{I}_2,\bm{I}_2]$ and $\bm{F}_\ell=[1,e^{\mathrm{i}\phi_{\ell 2}}]$ with $(\phi_{12},\ldots,\phi_{42})=(0,\psi,\pi,\pi+\psi)$. Then $\bm{P}=\bm{F}\bm{F}^{\mathsf H}/4$. Although $\bm{P}_{13}=0$, subarray~3 is linked to the reference via subarrays~2 and~4 in (a) and (b). Both paths vanish in (c).

In the basis $[\bm{U},\bm{U}_\perp]$, the commutator $[\bm{H},\bm{P}]$ has zero diagonal blocks and off-diagonal blocks that are negative adjoints of one another. Hence
\begin{equation}\label{eq:commutator-norm}
 \|[\bm{H},\bm{P}]\|_F^2
 =2\|(\bm{I}_M-\bm{P})\bm{H}\bm{U}\|_F^2.
\end{equation}
Evaluating the same norm in subarray coordinates using~\eqref{eq:block-commutator} gives
\begin{equation}\label{eq:graph-energy}
 \frac12\|[\bm{H},\bm{P}]\|_F^2
 =\sum_{\ell<m}w_{\ell m}(h_\ell-h_m)^2
 =\bm{h}^{\mathsf T}\bm{L}_w\bm{h}.
\end{equation}
Thus the graph energy is the squared norm of the spatial factor in~\eqref{eq:factored-normal-map}. Applying the extremal singular value bounds to the product in~\eqref{eq:factored-normal-map} yields
\begin{equation}\label{eq:laplacian-bounds}
 \sigma_{\min}^2(\bm{W})\bm{L}_w
 \preceq\bm{G}\preceq
 \sigma_{\max}^2(\bm{W})\bm{L}_w.
\end{equation}
Here $\sigma_{\min}(\bm{W})$ denotes the smallest of the $K$ singular values. Under the full-row-rank and connectivity conditions of Theorem~\ref{thm:graph},
\begin{equation}\label{eq:anchored-curvature-bound}
 \lambda_{\min}(\bm{G}_{aa})
 \ge\sigma_{\min}^2(\bm{W})\lambda_{\min}((\bm{L}_w)_{aa})>0.
\end{equation}
Deleting the reference row and column gives the grounded Laplacian $(\bm{L}_w)_{aa}$~\cite{Pirani2016}. In rotation synchronization, the weights in the information bound reflect the quality of pairwise measurements~\cite{Boumal2014}. In~\eqref{eq:laplacian-bounds}, the weights measure spatial coupling, and the singular values of $\bm{W}$ account separately for temporal excitation. Weak coupling or poor excitation can reduce the curvature bound even on a connected graph.

For the example in Fig.~\ref{fig:graph}, choosing $\bm{U}=\bm{F}/2$ gives $\bm{W}=2[-\bm{I}_2,\bm{I}_2]$ and hence $\bm{G}=8\bm{L}_w$ by~\eqref{eq:laplacian-bounds}. For $\bm{h}=(0,0,d,d)^{\mathsf T}$, only the vertical edges contribute to~\eqref{eq:graph-energy}. Thus $\bm{h}^{\mathsf T}\bm{G}\bm{h}$ equals $2d^2$, $d^2$, and $0$ in panels (a), (b), and (c), respectively.

\subsection{Temporal Excitation of the Sources}\label{sec:temporal-excitation}
The rank condition in Theorem~\ref{thm:graph} admits a test involving only the source waveforms and the sample times. Since $\bm{F}$ and $\bm{U}$ span the same $K$-dimensional space, $\bm{C}_F=\bm{U}^{\mathsf H}\bm{F}$ is nonsingular. From~\eqref{eq:true-svd},
\begin{equation}\label{eq:source-temporal-coordinates}
 \bm{C}_F\bm{S}=\bm{\Sigma}\bm{V}^{\mathsf H},
\end{equation}
so $\bm{S}$ and $\bm{V}^{\mathsf H}$ have the same row space and
\begin{equation}\label{eq:temporal-source-factor}
 \bm{W}=\bm{C}_F\bm{S}\bm{T}(\bm{I}_N-\bm{P}_t).
\end{equation}
Stack $\bm{S}$ above $\bm{S}\bm{T}$ and multiply the resulting matrix on the right by $[\bm{V},\bm{V}_\perp]$. The upper block row becomes $[\bm{S}\bm{V},0]$. Since $\bm{S}\bm{V}$ is nonsingular, elimination of the lower-left block leaves $\bm{S}\bm{T}\bm{V}_\perp$ in the lower-right block. It follows that
\begin{equation}\label{eq:stacked-temporal-rank}
 \operatorname{rank}\begin{bmatrix}\bm{S}\\\bm{S}\bm{T}\end{bmatrix}
 =K+\operatorname{rank}\{\bm{S}\bm{T}(\bm{I}_N-\bm{P}_t)\}.
\end{equation}
Combining~\eqref{eq:temporal-source-factor} and~\eqref{eq:stacked-temporal-rank} yields
\begin{equation}\label{eq:temporal-condition}
 \operatorname{rank}(\bm{W})=K
 \quad\Longleftrightarrow\quad
 \operatorname{rank}\begin{bmatrix}\bm{S}\\\bm{S}\bm{T}\end{bmatrix}=2K.
\end{equation}
Thus the time-weighted waveforms must contribute $K$ independent directions outside the original row space. A shift of the time origin leaves $\bm{W}$ unchanged, since $\bm{S}(\bm{I}_N-\bm{P}_t)=0$.

\begin{proposition}[Generic temporal excitation]\label{prop:temporal-genericity}
For distinct sample times and $N\ge2K$, $\bm{W}$ has full row rank for a generic $\bm{S}\in\mathbb C^{K\times N}$. This holds almost surely if the source samples have a joint density on $\mathbb C^{K\times N}$.
\end{proposition}
\begin{proof}
The determinant of the first $2K$ columns of the stacked matrix in~\eqref{eq:temporal-condition} is a polynomial in the entries of $\bm{S}$. For $\bm{S}=[\bm{I}_K,\bm{I}_K,0]$, it equals
\begin{equation}\label{eq:temporal-minor}
 \det\begin{bmatrix}\bm{I}_K&\bm{I}_K\\\bm{T}_1&\bm{T}_2\end{bmatrix}
 =\prod_{k=0}^{K-1}(t_{K+k}-t_k),
\end{equation}
where $\bm{T}_1$ and $\bm{T}_2$ are the first two $K\times K$ diagonal blocks of $\bm{T}$. The product is nonzero for distinct times. The rank-deficient set is therefore contained in the zero set of a nonzero polynomial, which has measure zero and empty interior.
\end{proof}

Full temporal excitation requires $N\ge 2K$. Even if $\bm{W}$ is rank deficient, the normal map can be injective on the $L-1$ relative-offset directions. The direct test for regular local identifiability is $\bm{G}_{aa}\succ0$.

\section{Joint Frequency Offset Estimation}\label{sec:solver}

We initialize the relative offsets from pairwise cross-products along a maximum spanning tree (MST) and refine all $L-1$ offsets jointly by local minimization of~\eqref{eq:tail-eigenvalues}. A single eigendecomposition of the spatial Gram matrix suffices to evaluate the criterion, its gradient, and its Hessian at each iterate.

\subsection{Initialization from Pairwise Cross-Products}\label{sec:initialization}

For the analysis of the initializer, assume a common source second moment $\bm{R}_s=\mathbb E\{\bm{s}[n]\bm{s}[n]^{\mathsf H}\}$. Let $d_{\ell m}^\star=\omega_\ell^\star-\omega_m^\star$ and $\bm R=\bm F\bm R_s\bm F^{\mathsf H}$. Let $\bm y_\ell[n]$ denote snapshot $n$ at subarray~$\ell$. Since the receiver noises are independent, \eqref{eq:model} gives
\begin{equation}\label{eq:cross-product-mean}
 \mathbb E\{\bm{y}_\ell[n]\bm{y}_m[n]^{\mathsf H}\}
 =\bm R_{\ell m}e^{\mathrm{i}d_{\ell m}^\star t_n},
 \quad \ell\ne m.
\end{equation}
Each nonzero entry of this mean has phase slope $d_{\ell m}^\star$. For each unordered subarray pair, we sum the individual periodograms~\cite{RifeBoorstyn1974} over all sensor pairs to obtain
\begin{equation}\label{eq:initial-periodogram}
 p_{\ell m}(\nu)=\left\|\sum_{n=0}^{N-1}
  \bm{y}_\ell[n]\bm{y}_m[n]^{\mathsf H}e^{-\mathrm{i}\nu t_n}
 \right\|_F^2.
\end{equation}
For two single-sensor subarrays and $K=1$, maximizing $p_{21}$ is equivalent to minimizing~\eqref{eq:tail-eigenvalues} since the diagonal entries of the Gram matrix are fixed. The same scalar search occurs in two-receiver differential Doppler estimation~\cite{Wang2022}. For multiple sources we use~\eqref{eq:initial-periodogram} only for initialization.

We search $|\nu|\le\Omega$ for pairs involving subarray~1 and $|\nu|\le\min(2\Omega,\pi)$ otherwise. A zero-padded $16N$-point fast Fourier transform (FFT) per sensor pair locates the largest in-band sample of $p_{\ell m}$. We refine it by a safeguarded Newton search within one grid spacing on either side, checking any search bound in this interval. For the resulting $\widehat d_{\ell m}$, we set $\widehat d_{m\ell}=-\widehat d_{\ell m}$ and assign the edge score
\[
 \rho_{\ell m}=\rho_{m\ell}=
 \frac{p_{\ell m}(\widehat d_{\ell m})}
 {\|\bm{Y}_\ell\|_F^2\|\bm{Y}_m\|_F^2}.
\]
Starting at subarray~1 with $u_1=0$, we apply Prim's algorithm. At each step we select the highest-scoring edge from a visited subarray $m$ to an unvisited subarray $\ell$, breaking ties in a fixed order, and set $u_\ell=u_m+\widehat d_{\ell m}$. Once the tree spans all subarrays, we set $\omega_\ell^{(0)}=\Pi_{[-\Omega,\Omega]}(\arg e^{\mathrm{i}u_\ell})$.

The scores differ from the projector weights in~\eqref{eq:graph-energy}. If $\bm R_s\succ0$, then $\bm P=\bm R\bm R^\dagger$, so any cut across which all blocks of $\bm R$ vanish also separates $\bm P$. Thus a connected projector graph admits a spanning tree of nonzero population cross-products. In finite samples, peak errors can accumulate along a path.

\subsection{Three Spatial Moments}\label{sec:moment-derivatives}

Compensation leaves each diagonal block of $\bm{C}_0$ unchanged. In the off-diagonal blocks, each differentiation of a phase factor with respect to an offset introduces a factor of $t_n$. Letting $\bm{z}[n]$ denote column $n$ of $\bm{Z}=\bm{Z}(\bm{\omega})$, we collect these time weights in three $M\times M$ spatial moments
\begin{equation}\label{eq:three-moments}
 \bm{C}_q=\bm{Z}\bm{T}^q\bm{Z}^{\mathsf H}
       =\sum_{n=0}^{N-1}t_n^q\bm{z}[n]\bm{z}[n]^{\mathsf H},
 \qquad q=0,1,2.
\end{equation}
Writing $\partial_\ell=\partial/\partial\omega_\ell$, we obtain from~\eqref{eq:compensated-data}
\begin{equation}\label{eq:data-derivative}
 \partial_\ell\bm{Z}=-\mathrm{i}\bm{E}_\ell\bm{Z}\bm{T}.
\end{equation}
Since $\bm{T}$ is real and diagonal, the product rule yields
\begin{equation}\label{eq:moment-derivative}
 \begin{split}
 \partial_\ell\bm{C}_q
 &=-\mathrm{i}\bm{E}_\ell\bm{Z}\bm{T}^{q+1}\bm{Z}^{\mathsf H}
   +\mathrm{i}\bm{Z}\bm{T}^{q+1}\bm{Z}^{\mathsf H}\bm{E}_\ell\\
 &=-\mathrm{i}[\bm{E}_\ell,\bm{C}_{q+1}],\qquad q=0,1.
 \end{split}
\end{equation}
Applying~\eqref{eq:moment-derivative} successively gives the derivatives of the spatial Gram matrix
\begin{equation}\label{eq:covariance-first-derivative}
 \bm{A}_\ell\equiv\partial_\ell\bm{C}_0
 =-\mathrm{i}[\bm{E}_\ell,\bm{C}_1],
\end{equation}
\begin{equation}\label{eq:covariance-second-derivative}
 \bm{B}_{\ell m}\equiv\partial_m\partial_\ell\bm{C}_0
 =-[\bm{E}_\ell,[\bm{E}_m,\bm{C}_2]].
\end{equation}
Both matrices are Hermitian, and $\bm{B}_{\ell m}=\bm{B}_{m\ell}$ since the row selectors commute.

\subsection{Gradient and Hessian of the Spectral Criterion}

Let $(\lambda_i,\bm{u}_i)$ be the ordered eigenpairs of $\bm{C}_0$ at the current iterate. Write $\bm{U}_s=[\bm{u}_1,\ldots,\bm{u}_K]$, $\bm{P}_s=\bm{U}_s\bm{U}_s^{\mathsf H}$, and
\begin{equation}\label{eq:noise-projector}
 \bm{P}_n=\bm{I}_M-\bm{P}_s=\sum_{r=K+1}^M\bm{u}_r\bm{u}_r^{\mathsf H}.
\end{equation}
The objective $f=\operatorname{tr}(\bm{P}_n\bm{C}_0)$ is a spectral function of a Hermitian matrix~\cite{Lewis1996}. For the real symmetric case, see the second-order analysis in~\cite{LewisSendov2001}. We differentiate the spectral projector under the gap condition
\begin{equation}\label{eq:eigengap}
 \delta_\lambda=\lambda_K-\lambda_{K+1}>0.
\end{equation}
Repeated eigenvalues within either group are allowed.

Differentiating $\bm{P}_n^2=\bm{P}_n$ and projecting onto each of the two subspaces yields
\begin{equation}\label{eq:projector-diagonal-derivative}
 \bm{P}_n(\partial_m\bm{P}_n)\bm{P}_n
 =\bm{P}_s(\partial_m\bm{P}_n)\bm{P}_s=0.
\end{equation}
Thus $\partial_m\bm{P}_n$ has only off-diagonal blocks in the eigenbasis partitioned at $K$. Since $\bm{C}_0$ is diagonal in this basis, $\operatorname{tr}((\partial_m\bm{P}_n)\bm{C}_0)=0$. The gradient reduces to
\begin{equation}\label{eq:gradient-trace}
 g_\ell\equiv\partial_\ell f=\operatorname{tr}(\bm{P}_n\bm{A}_\ell).
\end{equation}
Let $z_\ell=\operatorname{tr}[(\bm{P}_n\bm{C}_1)_{\ell\ell}]$. Since $\bm{P}_n$ and $\bm{C}_1$ are Hermitian, reversing their order conjugates this block trace. Substituting~\eqref{eq:covariance-first-derivative} into~\eqref{eq:gradient-trace} and cyclically permuting the factors yields
\begin{equation}\label{eq:gradient}
 g_\ell=-\mathrm{i}(\overline z_\ell-z_\ell)
       =-2\operatorname{Im}\operatorname{tr}[(\bm{P}_n\bm{C}_1)_{\ell\ell}].
\end{equation}

The variation of the fitted subspace enters the Hessian through the second term in
\begin{equation}\label{eq:hessian-product-rule}
 \mathcal H_{\ell m}
 =\operatorname{tr}(\bm{P}_n\bm{B}_{\ell m})
  +\operatorname{tr}((\partial_m\bm{P}_n)\bm{A}_\ell).
\end{equation}
To evaluate this term, differentiate $[\bm{C}_0,\bm{P}_n]=0$. Taking the $(i,r)$ entry in the eigenbasis for $i\le K$ and $r>K$ gives
\begin{equation}\label{eq:projector-cross-derivative}
 (\lambda_i-\lambda_r)\bm{u}_i^{\mathsf H}
 (\partial_m\bm{P}_n)\bm{u}_r
 =-\bm{u}_i^{\mathsf H}\bm{A}_m\bm{u}_r.
\end{equation}
With $a_{ir}^{(m)}=\bm{u}_i^{\mathsf H}\bm{A}_m\bm{u}_r$, Hermitian symmetry and~\eqref{eq:projector-diagonal-derivative} yield
\begin{equation}\label{eq:projector-derivative}
 \partial_m\bm{P}_n=-\sum_{i=1}^K\sum_{r=K+1}^M
 \frac{\bm{u}_i a_{ir}^{(m)}\bm{u}_r^{\mathsf H}
       +\bm{u}_r\overline{a_{ir}^{(m)}}\bm{u}_i^{\mathsf H}}
      {\lambda_i-\lambda_r}.
\end{equation}
Combining the conjugate terms in~\eqref{eq:hessian-product-rule} now gives the exact Hessian
\begin{equation}\label{eq:exact-hessian}
 \begin{split}
 \mathcal H_{\ell m}
 ={}&\operatorname{Re}\operatorname{tr}(\bm{P}_n\bm{B}_{\ell m})\\
 &-2\operatorname{Re}\sum_{i=1}^K\sum_{r=K+1}^M
       \frac{a_{ir}^{(\ell)}\overline{a_{ir}^{(m)}}}{\lambda_i-\lambda_r}.
 \end{split}
\end{equation}
The eigenvalue differences in~\eqref{eq:exact-hessian} are all at least $\delta_\lambda$. The first term can be computed directly from subarray blocks. Expanding~\eqref{eq:covariance-second-derivative} and using $\bm{E}_\ell\bm{E}_m=\delta_{\ell m}\bm{E}_\ell$, where $\delta_{\ell m}$ is the Kronecker delta, gives
\begin{equation}\label{eq:hessian-direct-blocks}
 \begin{split}
 \operatorname{Re}\operatorname{tr}(\bm{P}_n\bm{B}_{\ell m})
 ={}&2\operatorname{Re}\operatorname{tr}[(\bm{P}_n)_{m\ell}(\bm{C}_2)_{\ell m}]\\
 &-2\delta_{\ell m}\operatorname{Re}\operatorname{tr}[(\bm{P}_n\bm{C}_2)_{\ell\ell}].
 \end{split}
\end{equation}
This expression avoids storing the $L^2$ matrices $\bm{B}_{\ell m}$. The common-shift invariance implies $\bm{1}_L^{\mathsf T}\bm{g}=0$ and $\bm{\mathcal H}\bm{1}_L=0$. We use the subvector $\bm{g}_a$ and principal submatrix $\bm{\mathcal H}_{aa}$ in the update.

\subsection{Curvature at the Fitted Rank-\texorpdfstring{$K$}{K} Signal}\label{sec:gn}

The anchored Hessian may be indefinite, and a small gap can amplify the second term of~\eqref{eq:exact-hessian}. An alternative follows from the local expansion in Section~\ref{sec:identifiability}. We evaluate the curvature at the current best rank-$K$ fit $\widehat{\bm{X}}_K$, treating that fit as a noiseless signal.

Let $\bm{\Lambda}_s=\operatorname{diag}(\lambda_1,\ldots,\lambda_K)$. Since~\eqref{eq:eigengap} implies $\lambda_K>0$, the right singular vectors associated with $\bm{U}_s$ are
\begin{equation}\label{eq:right-singular-vectors}
 \bm{V}_s=\bm{Z}^{\mathsf H}\bm{U}_s\bm{\Lambda}_s^{-1/2}.
\end{equation}
Evaluating~\eqref{eq:temporal-factor} and~\eqref{eq:factored-normal-map} at $\widehat{\bm{X}}_K=\bm{U}_s\bm{\Lambda}_s^{1/2}\bm{V}_s^{\mathsf H}$ gives the temporal factor and the normal perturbation for offset $\ell$, respectively,
\begin{equation}\label{eq:current-temporal-factor}
 \bm{W}_s=\bm{\Lambda}_s^{1/2}\bm{V}_s^{\mathsf H}\bm{T}
               (\bm{I}_N-\bm{V}_s\bm{V}_s^{\mathsf H}),
\end{equation}
\begin{equation}\label{eq:current-normal-map}
 \widetilde{\mathcal N}_\ell
 =-\mathrm{i}\bm{P}_n\bm{E}_\ell\bm{U}_s\bm{W}_s.
\end{equation}
The Gram matrix of these perturbations depends on $\bm{W}_s$ only through $\bm{Q}=\bm{W}_s\bm{W}_s^{\mathsf H}$. Idempotence of $\bm{I}_N-\bm{V}_s\bm{V}_s^{\mathsf H}$ gives
\begin{equation}\label{eq:q-expanded}
 \begin{split}
 \bm{Q}={}&\bm{\Lambda}_s^{1/2}\bm{V}_s^{\mathsf H}\bm{T}^2\bm{V}_s\bm{\Lambda}_s^{1/2}\\
 &-\bm{\Lambda}_s^{1/2}\bm{V}_s^{\mathsf H}\bm{T}\bm{V}_s
       \bm{V}_s^{\mathsf H}\bm{T}\bm{V}_s\bm{\Lambda}_s^{1/2}.
 \end{split}
\end{equation}
By~\eqref{eq:right-singular-vectors}, $\bm{\Lambda}_s^{1/2}\bm{V}_s^{\mathsf H}=\bm{U}_s^{\mathsf H}\bm{Z}$ and
\begin{equation}\label{eq:temporal-middle-moment}
 \bm{V}_s^{\mathsf H}\bm{T}\bm{V}_s
 =\bm{\Lambda}_s^{-1/2}\bm{U}_s^{\mathsf H}\bm{C}_1\bm{U}_s\bm{\Lambda}_s^{-1/2}.
\end{equation}
Substituting these identities into~\eqref{eq:q-expanded} gives
\begin{equation}\label{eq:q-three-moments}
 \begin{split}
 \bm{Q}={}&\bm{U}_s^{\mathsf H}\bm{C}_2\bm{U}_s\\
 &-(\bm{U}_s^{\mathsf H}\bm{C}_1\bm{U}_s)\bm{\Lambda}_s^{-1}
        (\bm{U}_s^{\mathsf H}\bm{C}_1\bm{U}_s).
 \end{split}
\end{equation}
The factorization $\bm{Q}=\bm{W}_s\bm{W}_s^{\mathsf H}$ ensures positive semidefiniteness. In finite precision, one may symmetrize~\eqref{eq:q-three-moments} and set negative eigenvalues of roundoff magnitude to zero.

Using $\bm{P}_n^2=\bm{P}_n$ in the real inner product of two perturbations in~\eqref{eq:current-normal-map} gives
\begin{equation}\label{eq:gn-gram-trace}
 G_{\ell m}^{\rm GN}
 =\operatorname{Re}\operatorname{tr}\{\bm{Q}\bm{U}_s^{\mathsf H}
      \bm{E}_\ell\bm{P}_n\bm{E}_m\bm{U}_s\}.
\end{equation}
Cyclic permutation of the factors yields the block formula
\begin{equation}\label{eq:gn-gram-blocks}
 G_{\ell m}^{\rm GN}
 =\operatorname{Re}\operatorname{tr}\{(\bm{P}_n)_{\ell m}
                   (\bm{U}_s\bm{Q}\bm{U}_s^{\mathsf H})_{m\ell}\}.
\end{equation}
Equations~\eqref{eq:q-three-moments} and~\eqref{eq:gn-gram-blocks} avoid forming $\bm{V}_s$ and the $N\times N$ temporal projector.

We refer to $2\bm{G}^{\rm GN}$ as the \emph{zero-residual Gauss--Newton approximation}. It is positive semidefinite and annihilates $\bm{1}_L$. At the true offsets in the noiseless model, \eqref{eq:current-normal-map} coincides with~\eqref{eq:normal-map}, and both $2\bm{G}^{\rm GN}$ and the exact Hessian equal $2\bm{G}$. At nonzero residuals, $\widetilde{\mathcal N}_\ell$ in~\eqref{eq:current-normal-map} generally differs from the derivative of the fitting residual. Both updates use the exact gradient in~\eqref{eq:gradient}.

\subsection{Safeguarded Refinement}\label{sec:updates}

Write $F(\bm{x})=f((0,\bm{x}^{\mathsf T})^{\mathsf T})$ for $\bm{x}\in\mathcal B$. If the gap in~\eqref{eq:eigengap} is numerically indistinguishable from zero, we terminate the refinement and report the unresolved gap. At a resolved gap, choose
\begin{equation}\label{eq:curvature-selection}
 \bm{B}_c=
 \begin{cases}
  \bm{\mathcal H}_{aa}, & \delta_\lambda\ge\tau_\lambda\lambda_1,\quad
       \bm{\mathcal H}_{aa}\succ0,\\
  2\bm{G}_{aa}^{\rm GN}+\mu\bm{I}_{L-1}, & \text{otherwise},
 \end{cases}
\end{equation}
where $\tau_\lambda>0$ is a relative gap threshold and $\mu>0$ is a damping parameter.

The search direction solves
\begin{equation}\label{eq:search-direction}
 \bm{B}_c\bm{p}=-\bm{g}_a.
\end{equation}
For $\bm{g}_a\ne0$, we have $\bm{g}_a^{\mathsf T}\bm{p}=-\bm{p}^{\mathsf T}\bm{B}_c\bm{p}<0$. A frequency change of $\pi/(N-1)$ produces a phase change of $\pi$ across the record. We therefore set $\Delta_{\max}=\pi/(N-1)$ and scale each nonzero direction according to
\begin{equation}\label{eq:step-cap}
 \overline{\bm{p}}=\min\left\{1,\frac{\Delta_{\max}}{\|\bm{p}\|_\infty}\right\}\bm{p}.
\end{equation}
This limits the phase increment at either end of the centered record to $\pi/2$. Projection onto the box gives the feasible displacement
\begin{equation}\label{eq:projected-displacement}
 \bm{d}=\Pi_{\mathcal B}(\bm{x}+\overline{\bm{p}})-\bm{x}.
\end{equation}

Projection can alter the direction of the step. If $\bm{g}_a^{\mathsf T}\bm{d}\ge0$ or $\bm{d}$ is numerically negligible, we use the projected-gradient displacement
\begin{equation}\label{eq:projected-gradient}
 \bm{d}_{\rm pg}=\Pi_{\mathcal B}(\bm{x}-\gamma_{\rm pg}\bm{g}_a)-\bm{x},
 \qquad \gamma_{\rm pg}>0.
\end{equation}
The variational inequality for Euclidean projection, applied with the current feasible point $\bm{x}$, gives
\begin{equation}\label{eq:projected-gradient-descent}
 \bm{g}_a^{\mathsf T}\bm{d}_{\rm pg}
 \le-\frac{\|\bm{d}_{\rm pg}\|_2^2}{\gamma_{\rm pg}}.
\end{equation}
Consequently, $\bm{d}_{\rm pg}=0$ characterizes first-order stationarity on the box, and every nonzero $\bm{d}_{\rm pg}$ is a descent direction. If necessary, we scale this displacement as in~\eqref{eq:step-cap}. Convexity of $\mathcal B$ preserves feasibility under this scaling.

For fixed $\beta,c_A\in(0,1)$, we accept the first $\alpha\in\{1,\beta,\beta^2,\ldots\}$ satisfying the Armijo condition~\cite{Armijo1966}
\begin{equation}\label{eq:armijo}
 F(\bm{x}+\alpha\bm{d})
 \le F(\bm{x})+c_A\alpha\bm{g}_a^{\mathsf T}\bm{d}.
\end{equation}
All trial points lie on the feasible segment from $\bm{x}$ to $\bm{x}+\bm{d}$. Differentiability and strict descent ensure that sufficiently small steps satisfy~\eqref{eq:armijo}. If no step is accepted within the backtracking limit, Algorithm~\ref{alg:trr} returns the current estimate.

\begin{figure}[!t]
\refstepcounter{algorithm}\label{alg:trr}
\small\raggedright
\hrule\vspace{0.35em}
\textbf{Algorithm \thealgorithm\quad Temporal rank restoration}\par
\vspace{0.35em}\hrule\vspace{0.25em}
\textbf{Input}\quad $\{\bm{Y}_\ell\}_{\ell=1}^L$, $K$, $\Omega$, numerical parameters, tolerances, and iteration limits.\par
\textbf{Output}\quad Relative offsets $\widehat{\bm{\omega}}$ and termination status.
\begin{enumerate}
\setlength{\itemsep}{0.2em}\setlength{\parskip}{0pt}
\item Fix $\omega_1=0$. Initialize $\bm{x}$ from the peaks of~\eqref{eq:initial-periodogram} along the MST as in Section~\ref{sec:initialization}.
\item Form the moments in~\eqref{eq:three-moments} and diagonalize $\bm{C}_0$. Stop if the gap in~\eqref{eq:eigengap} is unresolved.
\item Evaluate~\eqref{eq:gradient} and~\eqref{eq:projected-gradient}. Stop if $\|\bm{d}_{\rm pg}\|_2$ is within tolerance.
\item Select $\bm{B}_c$ by~\eqref{eq:curvature-selection}, using either~\eqref{eq:exact-hessian} or~\eqref{eq:q-three-moments} and~\eqref{eq:gn-gram-blocks}.
\item Compute $\bm{d}$ by~\eqref{eq:search-direction}--\eqref{eq:projected-displacement}. If descent fails or the step is negligible, use $\bm{d}_{\rm pg}$ with the same step cap.
\item Backtrack until~\eqref{eq:armijo} holds. On failure, stop. Otherwise set $\bm{x}\leftarrow\bm{x}+\alpha\bm{d}$.
\item Repeat from step 2 unless the accepted step is small or the iteration limit has been reached.
\item On termination, return $\widehat{\bm{\omega}}=(0,\bm{x}^{\mathsf T})^{\mathsf T}$ and the stopping reason.
\end{enumerate}
\vspace{0.25em}\hrule
\end{figure}

\subsection{Computational Complexity}

For $J=\sum_{\ell<m}M_\ell M_m$, the $J$ FFTs of length $16N$, bounded peak searches, and Prim's algorithm cost $O(JN\log N+L^2)$ (47 FFTs versus 35 for the fixed reference in Section~\ref{sec:mc-model}). Each refinement iteration requires $O(NM^2)$ operations to form the moments and $O(M^3)$ to diagonalize $\bm{C}_0$. For fixed $L$, forming the matrices $\bm{U}_s^{\mathsf H}\bm{A}_\ell\bm{U}_n$, with $\bm{U}_n=[\bm{u}_{K+1},\ldots,\bm{u}_M]$, and combining their entries in~\eqref{eq:exact-hessian} costs at most $O(M^3)$. The linear solve costs $O((L-1)^3)$.

Thus, for fixed $L$, computing the search direction costs $O(NM^2+M^3)$ per iteration. Each backtracking trial requires only a new $\bm{C}_0$ and its eigenvalues. Refinement uses $O(M^2)$ additional storage apart from the observations and an optional $M\times N$ buffer for the compensated data.

\section{Application to Direction Finding}\label{sec:doa}

\subsection{Compensated Array Model}
Let $\epsilon_\ell=\widehat\omega_\ell-\omega_\ell^\star$ denote the estimation error at subarray~$\ell$. At the offsets returned by Algorithm~\ref{alg:trr}, the compensated observations satisfy
\begin{equation}\label{eq:compensated-block}
 \widehat{\bm{Z}}_\ell=\bm{F}_\ell\bm{S}\bm{D}(-\epsilon_\ell)
              +\bm{V}_\ell\bm{D}(-\widehat\omega_\ell).
\end{equation}
Exact compensation recovers the conventional partly calibrated array model with the static phases in~\eqref{eq:local-response}. With estimated offsets, the residual phase ramps perturb the common signal subspace and the noise rotations depend on the data. When the residual rotations are small over the record, existing DOA estimators for partly calibrated arrays can operate on $\bm{C}_0(\widehat{\bm{\omega}})/N$ under their respective identifiability conditions~\cite{PesaventoGershmanWong2002,SeeGershman2004}. In Section~\ref{sec:experiments}, we use the polynomial rooting version of rank reduction (Root-RARE)~\cite{PesaventoGershmanWong2002} for all compensation methods.

To the best of our knowledge, no existing estimator directly addresses the multisource receiver frequency offset estimation problem under the assumptions of Section II. We therefore use the MST initializer of Section~\ref{sec:initialization} as a standalone baseline to quantify the benefit of joint rank fitting. The conditional CRB provides a performance benchmark under the structured array model. For direction finding, we additionally consider uncompensated observations and exact frequency compensation to assess the practical benefit and residual performance loss of blind calibration.

\begin{figure*}[!t]
\centering
\subfloat[]{\includegraphics[width=.485\textwidth]{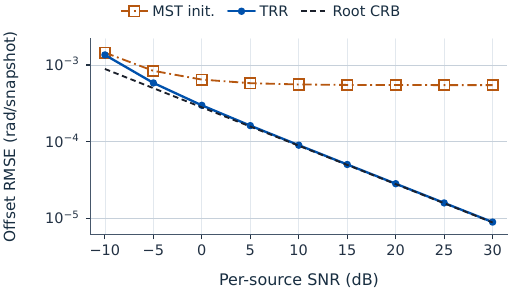}\label{fig:snr-offset}}\hfill
\subfloat[]{\includegraphics[width=.485\textwidth]{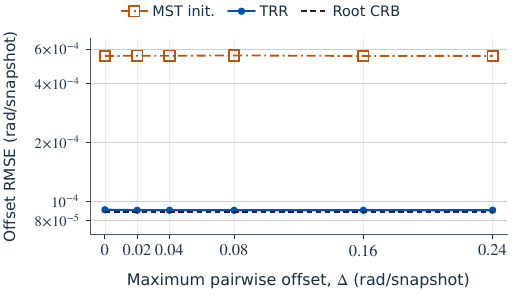}\label{fig:spread-offset}}
\caption{Relative frequency offset RMSE for $K=7$ sources and $N=256$ snapshots. (a) Per-source SNR varies at $\Delta=0.08$ rad/snapshot. (b) The maximum pairwise offset varies at 10~dB. TRR starts from the MST estimates (MST init.). Its RMSE nearly coincides with the root CRB in (b).}
\label{fig:offset-snr-drift}
\end{figure*}

\subsection{Conditional Angular Information}\label{sec:crlb}
Yeredor and Angel~\cite{YeredorAngel2011} derived a conditional bound for differential delay and Doppler with an unknown deterministic waveform. Following the conditional array model of~\cite{StoicaNehorai1989}, we derive the angular Cram\'er--Rao bound (CRB) from the original observations in~\eqref{eq:model}. We use the physical array response in~\eqref{eq:local-response} and treat the complex source samples, static phases, and relative offsets as nuisance parameters for direction finding.

Let $\bm{\theta}$ collect the $K$ directions and let $\bm{\phi}$ collect the $(L-1)K$ nonreference phases in subarray order. With $\bm{\xi}=(\bm{\theta}^{\mathsf T},\bm{\phi}^{\mathsf T},\bm{\omega}_a^{\mathsf T})^{\mathsf T}$, the raw snapshot mean is
\begin{align}
 \bm{\mu}_n&=\bm{\Gamma}_n(\bm{\omega})\bm{F}(\bm{\theta},\bm{\phi})\bm{s}[n],
 \label{eq:snapshot-mean}\\
 \bm{\Gamma}_n(\bm{\omega})&=\sum_{\ell=1}^L e^{\mathrm{i}\omega_\ell t_n}\bm{E}_\ell.
 \label{eq:spatial-modulation}
\end{align}
For real parameters $p$ and $q$ entering only the mean, the Gaussian Slepian--Bangs formula~\cite{Besson2013} gives
\begin{equation}\label{eq:mean-information}
 [\bm{\mathcal I}]_{pq}
 =\frac{2}{\sigma^2}\operatorname{Re}\sum_{n=0}^{N-1}
  (\partial_p\bm{\mu}_n)^{\mathsf H}(\partial_q\bm{\mu}_n).
\end{equation}
We first differentiate $\bm{\mu}_n$ and then premultiply all derivatives at snapshot $n$ by the fixed unitary matrix $\bm{\Gamma}_n(\bm{\omega}^\star)^{\mathsf H}$. This change of coordinates preserves the inner products in~\eqref{eq:mean-information}. Writing $\bm{f}_k$ for column $k$ of $\bm{F}$, the resulting Jacobian $\bm{J}_n$ with respect to $\bm{\xi}$ has columns
\begin{align}
 \bm{j}_{\theta_k,n}&=\dot{\bm{f}}_k s_k[n],\label{eq:angle-jacobian}\\
 \bm{j}_{\phi_{\ell k},n}&=\mathrm{i}\bm{E}_\ell\bm{f}_k s_k[n],\qquad \ell\ge2,
 \label{eq:phase-jacobian}\\
 \bm{j}_{\omega_\ell,n}&=\mathrm{i} t_n\bm{E}_\ell\bm{F}\bm{s}[n],\qquad \ell\ge2,
 \label{eq:offset-jacobian}
\end{align}
where
\begin{equation}\label{eq:steering-derivative}
 \dot{\bm{f}}_k=\operatorname{col}_\ell\{e^{\mathrm{i}\phi_{\ell k}}
                   \partial_\theta\bm{a}_\ell(\theta_k)\}.
\end{equation}
We hold the static phases fixed in~\eqref{eq:steering-derivative} because they are free parameters. The factor $t_n$ in~\eqref{eq:offset-jacobian} distinguishes a change in receiver frequency from a change in static phase.

Source variations at snapshot $n$ generate all vectors $\bm{F}\,\mathrm{d}\bm{s}[n]$ with $\mathrm{d}\bm{s}[n]\in\mathbb C^K$. Eliminating their real and imaginary parts amounts to projecting each column of $\bm{J}_n$ onto the orthogonal complement of $\operatorname{range}(\bm{F})$. Since a separate source vector is estimated at each snapshot, this projection precedes summation over $n$. With $\bm{P}_\perp=\bm{I}_M-\bm{F}\bm{F}^\dagger$, the resulting information is
\begin{equation}\label{eq:source-eliminated-information}
 \bm{\mathcal I}_\xi
 =\frac{2}{\sigma^2}\operatorname{Re}
       \sum_{n=0}^{N-1}\bm{J}_n^{\mathsf H}\bm{P}_\perp\bm{J}_n.
\end{equation}
An unknown noise variance leaves~\eqref{eq:source-eliminated-information} unchanged because its Gaussian score is orthogonal in expectation to the mean scores.

Each static phase and each frequency offset is a real parameter shared by all snapshots. Set $\bm{\eta}=(\bm{\phi}^{\mathsf T},\bm{\omega}_a^{\mathsf T})^{\mathsf T}$ and partition $\bm{J}_n=[\bm{J}_{\theta,n},\bm{J}_{\eta,n}]$. We stack the projected derivatives over the entire record and form
\begin{equation}\label{eq:projected-real-jacobian}
 \bm{D}_q=\begin{bmatrix}
  \operatorname{Re}\operatorname{col}_n\{\bm{P}_\perp\bm{J}_{q,n}\}\\
  \operatorname{Im}\operatorname{col}_n\{\bm{P}_\perp\bm{J}_{q,n}\}
 \end{bmatrix},\qquad q\in\{\theta,\eta\}.
\end{equation}
The Gram blocks of $[\bm{D}_\theta,\bm{D}_\eta]$ reproduce~\eqref{eq:source-eliminated-information} up to the factor $2/\sigma^2$. Removing the real span of the nuisance derivatives gives
\begin{equation}\label{eq:angular-information-projection}
 \bm{\mathcal I}_{\theta\mid\eta}
 =\frac{2}{\sigma^2}\bm{D}_\theta^{\mathsf T}
     (\bm{I}_{2MN}-\bm{D}_\eta\bm{D}_\eta^\dagger)\bm{D}_\theta.
\end{equation}
A real QR factorization with rank detection or an SVD of $\bm{D}_\eta$ suffices to apply this projection. When the nuisance block is nonsingular,~\eqref{eq:angular-information-projection} is the Schur complement
\begin{equation}\label{eq:angular-information}
 \bm{\mathcal I}_{\theta\mid\eta}
 =\bm{\mathcal I}_{\theta\theta}
  -\bm{\mathcal I}_{\theta\eta}\bm{\mathcal I}_{\eta\eta}^{-1}
                            \bm{\mathcal I}_{\eta\theta}.
\end{equation}

\subsection{Effect of Unknown Offsets on Angular Accuracy}
Assume an interior parameter point with fixed source labels and $\bm{\mathcal I}_{\theta\mid\eta}\succ0$. For a regular estimator locally unbiased with respect to the full model, the conditional bound is
\begin{equation}\label{eq:angular-crlb}
 \operatorname{Cov}(\widehat{\bm{\theta}}\mid\bm{S})\succeq
 \bm{C}_\theta=\bm{\mathcal I}_{\theta\mid\eta}^{-1}.
\end{equation}
Angular identifiability also depends on the steering derivatives in~\eqref{eq:steering-derivative}, which do not enter the rank criterion in Theorem~\ref{thm:graph}.

For fixed $\bm{F}$, $\bm{S}$, and $\sigma^2$, the derivative columns in~\eqref{eq:angle-jacobian}--\eqref{eq:offset-jacobian} are independent of the true offsets. The conditional bound is therefore invariant to the offset values. Prior knowledge of the offsets removes their derivative columns from $\bm{D}_\eta$, leaving only the static phases. This can only increase the efficient angular information, so
\begin{equation}\label{eq:known-offset-order}
 \bm{C}_\theta^{\rm known\text{-}offset}\preceq\bm{C}_\theta.
\end{equation}

For $N_{\rm MC}$ realizations of the source samples, the root CRB in degrees is
\begin{equation}\label{eq:root-crlb}
 \operatorname{RootCRB}_\theta
 =\frac{180}{\pi}
  \left[\frac{1}{K N_{\rm MC}}
     \sum_{r=1}^{N_{\rm MC}}\operatorname{tr}\bm{C}_\theta(\bm{S}^{(r)})\right]^{1/2}.
\end{equation}

\section{Numerical Experiments}\label{sec:experiments}

We vary the record length and the coupling between subarrays to study the temporal and spatial factors in~\eqref{eq:factored-normal-map}.

\begin{figure*}[!t]
\centering
\subfloat[]{\includegraphics[width=.485\textwidth]{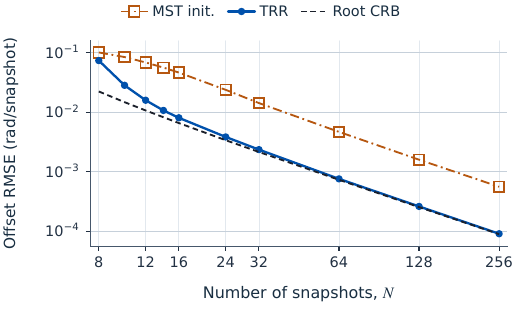}\label{fig:snap-offset}}\hfill
\subfloat[]{\includegraphics[width=.485\textwidth]{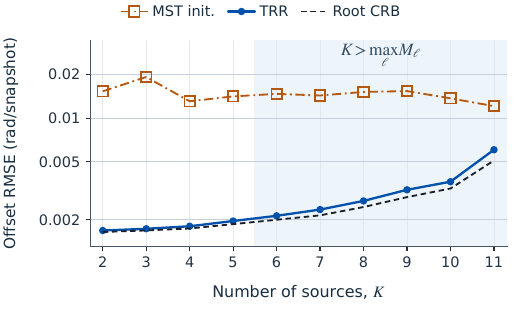}\label{fig:sources-offset}}
\caption{Relative frequency offset RMSE at $\Delta=0.08$ rad/snapshot. (a) Record length varies at $K=7$ and 10~dB per source. The first five sample sizes are $8,10,12,14,16$. (b) Source count varies at $N=32$ and a fixed total SNR of $10\log_{10}70$~dB. In the shaded region, every subarray has fewer than $K$ sensors.}
\label{fig:offset-nk}
\end{figure*}

\subsection{Simulation Setup and Error Measures}\label{sec:mc-model}
Three collinear uniform linear subarrays have $5$, $3$, and $4$ sensors spaced half a wavelength apart. We use their first-sensor positions $0$, $47.3$, and $114.7$ (in half-wavelengths) only to generate data. At the first snapshot a sensor at position $p$ has response $e^{-\mathrm{i}\pi p\sin\theta}$. Centering time as in~\eqref{eq:times} adds $\omega_\ell^\star(N-1)/2$ to the static phases at subarray~$\ell$. Root-RARE uses the local subarray geometry and the known source count.

We take the first $K$ entries of the angle vector (in degrees)
\[
\begin{aligned}
 (&0.9,\,9.7,\,-10.6,\,20.2,\,-20.4,\,30.7,\,-30.5,\\
  &40.9,\,-40.7,\,51.2,\,-50.8).
\end{aligned}
\]
The source samples are independent zero-mean proper complex Gaussian variables with unit variance. The per-source SNR is $10\log_{10}(1/\sigma^2)$ dB. We set
\begin{equation}\label{eq:simulation-offsets}
 \bm{\omega}^\star=\Delta(0,7/16,-9/16)^{\mathsf T},
 \qquad \Omega=0.15,
\end{equation}
where $\Delta=\max_{\ell,m}|\omega_\ell^\star-\omega_m^\star|$. All offsets are in radians per snapshot. The default values are $K=7$, $N=256$, $\Delta=0.08$, and $\mathrm{SNR}=10$~dB. At this source count, no subarray alone can span the seven-dimensional temporal signal space.

We compare the MST estimates with the output of Algorithm~\ref{alg:trr} (TRR). We also refine the fixed-reference estimates $\omega_\ell^{(0)}=\widehat d_{\ell 1}$ for $\ell\ge2$ using the same observations and peak search on common edges. We set $\tau_\lambda=10^{-8}$, $\beta=1/2$, and $c_A=10^{-4}$. The tolerances for the projected displacement and the accepted step are both $10^{-10}$. We allow 20 outer iterations and up to 20 backtracking trials per iteration.

Each point uses $N_{\rm MC}=5000$ independent trials. Within a trial, records of length $N$ consist of the first $N$ snapshots. The offset root-mean-square error (RMSE) over all trials is
\begin{equation}\label{eq:offset-rmse}
 {\rm RMSE}_{\omega}=
 \left[\frac{\sum_{r=1}^{N_{\rm MC}}
 \|\widehat{\bm{\omega}}_a^{(r)}-\bm{\omega}_a^\star\|_2^2}
 {(L-1)N_{\rm MC}}\right]^{1/2}.
\end{equation}
We retain boundary solutions. For four receivers, a gross error occurs if $\max_{\ell\ge2}|\widehat\omega_\ell-\omega_\ell^\star|>2\pi/N$.
For the offset reference, write $\bm{D}_\eta=[\bm{D}_\phi,\bm{D}_\omega]$ in~\eqref{eq:projected-real-jacobian} and set $\bm{D}_\nu=[\bm{D}_\theta,\bm{D}_\phi]$. Interchanging the roles of the angles and offsets in~\eqref{eq:angular-information-projection} gives
\begin{equation}\label{eq:offset-info-exp}
 \bm{\mathcal I}_{\omega\mid\nu}=\frac{2}{\sigma^2}
 \bm{D}_\omega^{\mathsf T}(\bm{I}_{2MN}-\bm{D}_\nu\bm{D}_\nu^\dagger)\bm{D}_\omega .
\end{equation}
We average $\operatorname{tr}(\bm{\mathcal I}_{\omega\mid\nu}^{-1})/(L-1)$ over trials before taking the square root. Both this reference and~\eqref{eq:root-crlb} assume local unbiasedness under the structured model.

\begin{figure}[!t]
\centering
\includegraphics[width=\columnwidth]{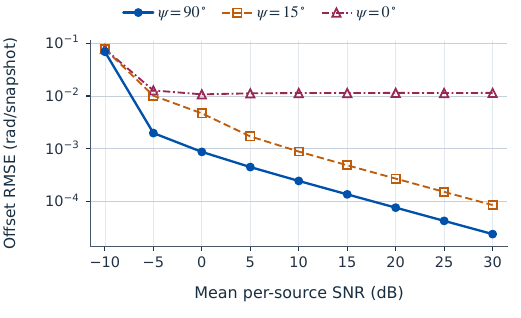}
\caption{TRR offset RMSE for the four single-sensor subarrays of Section~\ref{sec:identifiability} with $N=256$ and source powers $(1.5,0.5)$. The edges joining $\{1,2\}$ to $\{3,4\}$ weaken as $\psi$ decreases. The graph disconnects at $\psi=0^\circ$.}
\label{fig:offset-graph}
\end{figure}

\begin{figure*}[!t]
\centering
\subfloat[]{\includegraphics[width=.485\textwidth]{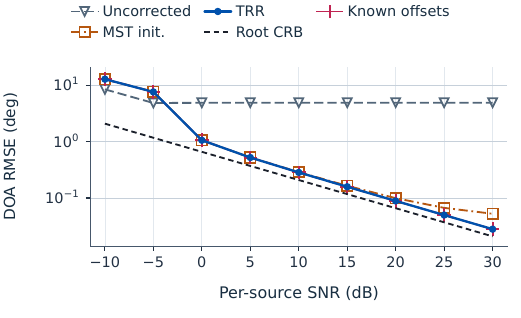}\label{fig:snr-doa}}\hfill
\subfloat[]{\includegraphics[width=.485\textwidth]{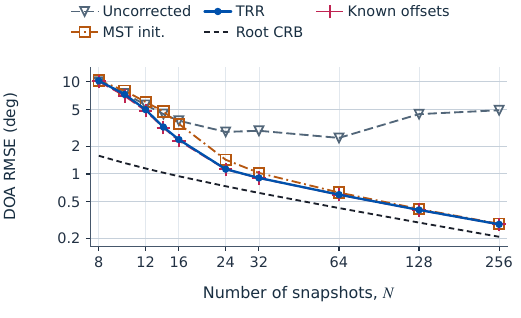}\label{fig:snap-doa}}
\caption{Root-RARE DOA RMSE for $K=7$ and $\Delta=0.08$ rad/snapshot. (a) Per-source SNR varies at $N=256$. (b) Record length varies at 10~dB. All methods use the same noisy data. The known-offset curve uses exact compensation. The root CRB treats the offsets as unknown.}
\label{fig:doa-snr-n}
\end{figure*}

\subsection{Offset Accuracy Versus SNR and Drift}\label{sec:exp-offset}
In Fig.~\ref{fig:offset-snr-drift}(a), raising the SNR from 10 to 30~dB lowers the MST initialization RMSE only from $5.59\times10^{-4}$ to $5.48\times10^{-4}$. Even without receiver noise, the source cross-products fluctuate about their means in~\eqref{eq:cross-product-mean}. Joint fitting exploits the exact rank-$K$ structure of the entire noiseless record. Over the same SNR range, the TRR error falls tenfold, from $9.04\times10^{-5}$ to $9.00\times10^{-6}$. At 10~dB, the TRR RMSE is $1.7\%$ above the root CRB of $8.90\times10^{-5}$. At $-10$~dB, refinement reduces the MST error by $6.5\%$, but the TRR error remains $52.5\%$ above the root CRB.

At 10~dB, the fixed reference gives a smaller initial RMSE of $3.81\times10^{-4}$. Both starts yield $9.04\times10^{-5}$ after refinement. With the MST, the median time per trial for both stages rises from 2.136 to 2.831~ms (24 interleaved batches of 125 trials per method, one thread).

In Fig.~\ref{fig:offset-snr-drift}(b), the TRR RMSE varies by less than $0.6\%$ as $\Delta$ increases from 0 to 0.24. This weak dependence agrees with~\eqref{eq:residual-modulation}, where only the offset errors enter the phase ramps. The static phase change due to time centering is a blockwise unitary rotation that preserves the singular values. At the largest spread, $\max_\ell|\omega_\ell^\star|=0.135<\Omega$.

\subsection{Short Records and Number of Sources}\label{sec:exp-short}
With $K=7$ sources and $M=12$ sensors, the rank criterion in~\eqref{eq:tail-singular-values} uses one, three, and five trailing singular values at $N=8$, 10, and 12, respectively. All three record lengths fall below the $2K=14$ snapshots required for full temporal excitation. We therefore test regular local identifiability directly using $\bm{G}_{aa}$.

We evaluated $\bm{W}$ and $\bm{G}_{aa}$ on the noiseless data in each trial of Fig.~\ref{fig:offset-nk}(a) using a relative tolerance of $10^{-10}$. At $N=8$, $\bm{W}$ had rank one, yet $\bm{G}_{aa}$ was positive definite in all 5000 trials. The smallest observed ratio $\lambda_{\min}(\bm{G}_{aa})/\lambda_{\max}(\bm{G}_{aa})$ exceeded $0.007$. The normal map in~\eqref{eq:factored-normal-map} thus distinguished both relative-offset directions even with a single temporal direction outside the source row space. $\bm{G}_{aa}$ remained positive definite in all trials at each larger record length tested.

\begin{table}[!t]
\centering
\caption{Local Curvature and the Effect of Joint Refinement for Short Records ($M=12$, $K=7$)}
\label{tab:short}
\footnotesize
\setlength{\tabcolsep}{2pt}
\begin{tabular*}{\columnwidth}{@{\extracolsep{\fill}}rrrrcr@{}}
\toprule
 & \multicolumn{2}{c}{Noiseless} & \multicolumn{3}{c}{10~dB per source}\\
\cmidrule(lr){2-3}\cmidrule(l){4-6}
$N$ & $\operatorname{rank}(\bm{W})$ & Median $\lambda_{\min}(\bm{G}_{aa})$ & Ratio & 95\% interval & Improved\\
\midrule
 8 & 1 & 9.72 & 0.730 & $[0.718, 0.743]$ & 3582 \\
10 & 3 & 63.7 & 0.335 & $[0.326, 0.344]$ & 4532 \\
12 & 5 & 163 & 0.231 & $[0.226, 0.237]$ & 4681 \\
14 & 7 & 318 & 0.190 & $[0.186, 0.195]$ & 4746 \\
16 & 7 & 543 & 0.173 & $[0.169, 0.178]$ & 4752 \\
\bottomrule
\end{tabular*}
\par\smallskip
\parbox{\columnwidth}{The ratio is the TRR offset RMSE divided by the MST initialization RMSE. Pointwise percentile intervals use 5000 paired bootstrap resamples. The last column counts the trials, out of 5000, in which refinement reduced the Euclidean norm of the offset error.}
\end{table}

At $N=8$ and 10~dB, the TRR RMSE was $0.0741$ rad/snapshot, more than three times the root CRB of $0.0224$. Refinement improved the initial estimates in $3582$ of $5000$ trials at $N=8$ and in $4681$ at $N=12$ (Table~\ref{tab:short}). At $N=12$, the RMSE fell from $0.0690$ to $0.0159$ rad/snapshot while $\bm{W}$ was still rank deficient.

In Fig.~\ref{fig:offset-nk}(b), we fix $N=32$ and $K/\sigma^2=70$. Each additional source changes the projector and lowers the per-source SNR. As $K$ exceeds the largest subarray size, the TRR RMSE rises from $1.96\times10^{-3}$ at $K=5$ to $2.13\times10^{-3}$ at $K=6$. At $K=11$, only one trailing eigenvalue remains. The RMSE reaches $6.06\times10^{-3}$, compared with a root CRB of $5.11\times10^{-3}$.

At $K=2$ and $3$, the three largest squared errors after refinement account for $78.7\%$ and $78.1\%$ of the total with the fixed reference, compared with $0.739\%$ and $0.740\%$ with the MST. Both paired 95\% bootstrap intervals for the RMSE ratio (MST to fixed reference) include one.

\subsection{Coupling Between Subarrays}\label{sec:exp-connectivity}
For the four single-sensor subarrays in Fig.~\ref{fig:graph}, we take $N=256$ snapshots and set $\bm{\omega}^\star=(0,0.035,-0.045,-0.01)^{\mathsf T}$. In Fig.~\ref{fig:offset-graph}, source powers $(1.5,0.5)$ give $\bm R_{31}=1$ even though $\bm P_{31}=0$. The SNR is based on the mean source power.

The two edges crossing the cut between $\{1,2\}$ and $\{3,4\}$ have weights $w_{14}=w_{23}=\sin^2(\psi/2)/4$. The weakly coupled case uses $\psi=15^\circ$ in place of $60^\circ$ in Fig.~\ref{fig:graph}(b). Reducing $\psi$ from $90^\circ$ to $15^\circ$ preserves connectivity and reduces the graph energy in~\eqref{eq:graph-energy} for $\bm{h}=(0,0,d,d)^{\mathsf T}$ by a factor of 29.3. At 10~dB in Fig.~\ref{fig:offset-graph}, the RMSE increases by a factor of 3.60, from $2.47\times10^{-4}$ to $8.88\times10^{-4}$. Both errors decrease as the SNR increases.

At $\psi=0^\circ$, the graph splits into two components [Fig.~\ref{fig:graph}(c)]. A common shift $d$ of subarrays~3 and~4 leaves $f(\bm{\omega}^\star+\bm{h})=0$ for every feasible $d$ (Section~\ref{sec:coupling}). The observed offset RMSE remains near $0.0114$ rad/snapshot from 10 to 30~dB.

\begin{table}[!t]
\centering
\caption{Offset RMSE ($10^{-3}$ rad/snapshot) and Gross Errors in 5000 Trials at $\psi=90^\circ$, $N=256$, and 10~dB}
\label{tab:mstpower}
\footnotesize
\setlength{\tabcolsep}{1.5pt}
\begin{tabular*}{\columnwidth}{@{\extracolsep{\fill}}lrrrr@{}}
\toprule
$(P_1,P_2)$ & $(1.5,0.5)$ & $(1.2,0.8)$ & $(1.1,0.9)$ & $(1.0,1.0)$ \\
\midrule
Star init. & 0.767 (0) & 11.87 (213) & 43.20 (2477) & 57.28 (4221)\\
Star + TRR & 0.2468 (0) & 11.61 (213) & 42.93 (2469) & 56.86 (4207)\\
MST init. & 0.800 (0) & 1.071 (0) & 1.118 (0) & 1.135 (0)\\
MST + TRR & 0.2468 (0) & 0.2470 (0) & 0.2471 (0) & 0.2472 (0)\\
\bottomrule
\end{tabular*}
\par\smallskip
\parbox{\columnwidth}{Star uses subarray~1 as the fixed reference. Parentheses give the number of trials with a gross error.}
\end{table}

At $\psi=90^\circ$, we vary the powers with $P_1+P_2=2$ (Table~\ref{tab:mstpower}). At equal powers, $\bm R_{31}=P_1-P_2=0$. The MST bypasses this link via subarray~2 or~4 in all 5000 trials. After refinement at 10~dB, the fixed reference gives 4207 gross errors and the MST gives none. At $-10$~dB with powers $(1.5,0.5)$, the MST reduces the gross-error rate from $74.10\%$ to $59.32\%$ but increases the RMSE from 0.0626 to 0.0688 rad/snapshot.

\begin{figure}[!t]
\centering
\includegraphics[width=\columnwidth]{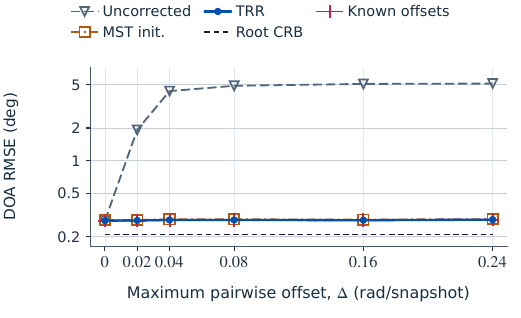}
\caption{Root-RARE DOA RMSE versus the maximum pairwise offset for $K=7$, $N=256$, and 10~dB per source. The curves for TRR and known offsets nearly coincide.}
\label{fig:doa-spread}
\end{figure}

\subsection{Direction Finding After Compensation}\label{sec:exp-doa}
For the three linear subarrays, Root-RARE selects the $K$ roots of largest modulus inside the unit circle and returns $K$ directions in every trial. We sort the estimated and true DOAs separately and compute the RMSE over all $K N_{\rm MC}$ paired errors without clipping. At low SNR, this pairing can differ from the fixed labeling used in~\eqref{eq:root-crlb}.

At 10~dB in Fig.~\ref{fig:doa-snr-n}(a), TRR reduces the DOA RMSE from $4.907^\circ$ without compensation to $0.2843^\circ$, close to $0.2842^\circ$ with known offsets. At $-10$ and $-5$~dB, even exact compensation gives larger errors than leaving the data uncompensated ($12.82^\circ$ versus $8.46^\circ$ at $-10$~dB).

At $N=12$ in Fig.~\ref{fig:doa-snr-n}(b), refining the MST estimates reduces the offset RMSE by $76.9\%$ but the angular RMSE by only $17.5\%$, from $6.033^\circ$ to $4.977^\circ$. Even with known offsets, the angular RMSE is $4.852^\circ$. By $N=32$, TRR and exact compensation yield $0.906^\circ$ and $0.903^\circ$, respectively.

Increasing $\Delta$ from 0 to 0.24 in Fig.~\ref{fig:doa-spread} raises the uncompensated RMSE from $0.280^\circ$ to $5.145^\circ$. At the largest spread, TRR gives $0.2859^\circ$ and exact compensation gives $0.2857^\circ$, consistent with the weak dependence on $\Delta$ in Fig.~\ref{fig:offset-snr-drift}(b).

\section{Conclusion}\label{sec:conclusion}
We have proposed temporal rank restoration for blind estimation of relative frequency offsets in partly calibrated arrays. By fitting a common temporal subspace to the compensated observations, TRR enables frequency calibration without prior knowledge of the array manifold or source waveforms, even when each subarray has fewer sensors than sources. We have shown that, under full temporal excitation, connectivity of the spatial projector graph is necessary and sufficient for regular local identifiability of the relative offsets in the rank-relaxed model. The curvature bounds further quantify the respective effects of spatial coupling and temporal excitation on the sensitivity of the rank criterion to offset errors. We have also derived conditional Cramér–Rao bounds for frequency offset and DOA estimation under the structured array model. Numerical results show that, for long records at moderate to high SNR, the mean squared error of the TRR estimates approaches the conditional Cramér–Rao bound, and Root-RARE achieves nearly the same DOA estimation accuracy with TRR compensation as with known offsets.

\section*{Acknowledgment}
The authors used OpenAI’s ChatGPT to assist with manuscript editing, literature review, the development of code for generating Figs. 1–3, and an internal review of the mathematical derivations. ChatGPT was also used to assist in verifying and visualizing the experimental results. The authors reviewed all AI-assisted content and take full responsibility for the final manuscript.

\begin{IEEEbiography}[{\includegraphics[width=1in,height=1.25in,clip,keepaspectratio]{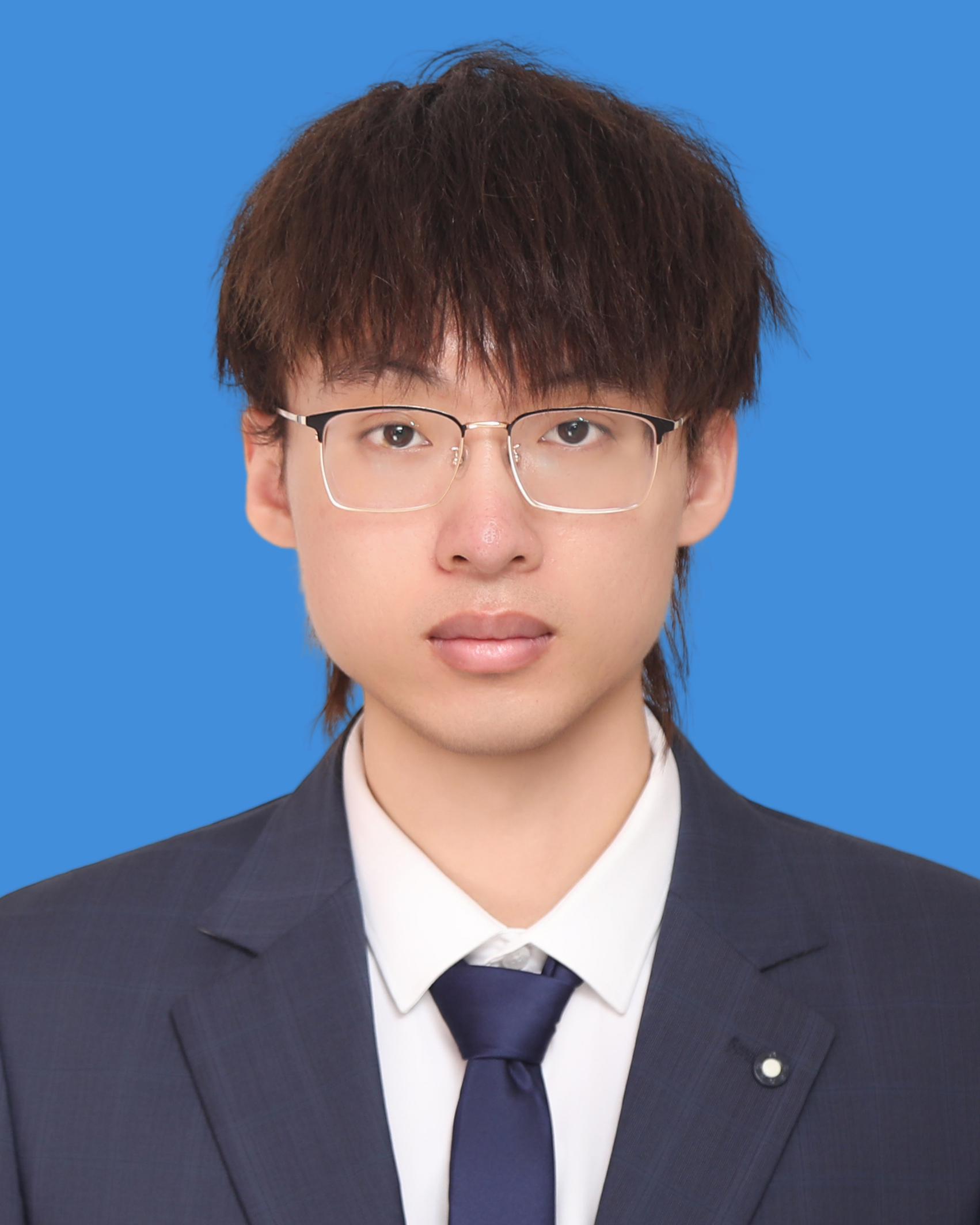}}]{Jialang Li}(Student Member, IEEE) was born in Daqing, China, in 2000. He received B.E.degree in electrical information engineering from Harbin Engineering University, Harbin, China, in 2023. He is currently working toward the Ph.D. degree in  information and communication engineering with the College of Information and Communication Engineering, Harbin Engineering University, Harbin, China.\par
His research interests include direction of arrival estimation, manifold optimization, convex optimization, and compressive sensing.
\end{IEEEbiography}

\begin{IEEEbiography}[{\includegraphics[width=1in,height=1.25in,clip,keepaspectratio]{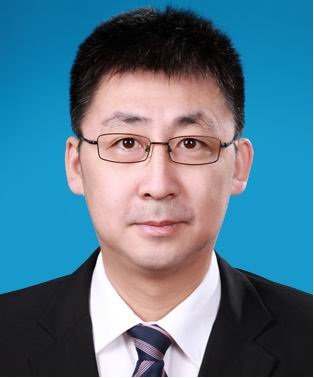}}]{Lutao Liu}(Senior Member, IEEE) was born in Harbin, China, in 1977. He received the B.A. degree in electrical engineering from Southeast University of China, Nanjing, China, in 2000, the M.Sc. degree in telecommunication engineering from the Harbin Institute of Technology, Harbin, in 2003, the M.Sc. degree in microelectronics from the Delft University of Technology, Delft, The Netherlands, in 2005, and the Ph.D. degree in telecommunication engineering from Harbin Engineering University, Harbin, in 2011.\par He was a Visiting Scholar with Signal Processing and Communication (SPAC) Laboratory, Stevens Institute of Technology, Hoboken, NJ, USA, in 2013. He is currently an Associate Professor with the College of Information and Telecommunication, Harbin Engineering University. His research interests include the general area of signal processing for telecommunication\end{IEEEbiography}

\begin{IEEEbiography}[{\includegraphics[width=1in,height=1.25in,clip,keepaspectratio]{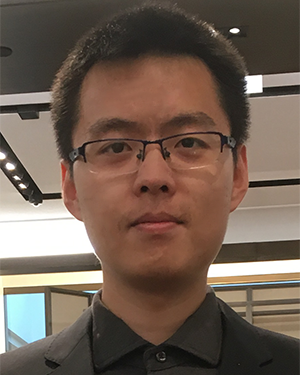}}]{Muran Guo}(Member, IEEE) received his Ph.D. from Harbin Engineering University in 2019. From October 2016 to April 2018, he was a visiting student at the Advanced Signal Processing Laboratory in Temple University, USA. He is currently an Associate Professor at the College of Information and Communication Engineering, Harbin Engineering University. His primary research interests include array signal processing, compressed sensing, and wideband signal detection and recognition. He was the Session chair of Chinese Conference on Information Fusion in 2025 and ICSPS 2025.
\end{IEEEbiography}
\end{document}